\documentclass[%
 reprint,%
 amsmath,amssymb,
 aps, physrev,
]{revtex4-2}

\usepackage{graphicx}%
\usepackage{array}[=2016-10-06]
\usepackage{bm}%
\usepackage{physics}
\usepackage{xcolor}
\usepackage{bbm}
\usepackage{newfloat}
\DeclareFloatingEnvironment[name=Algorithm, placement=tbp, within=none]{algorithm}
\usepackage{algpseudocode}
\usepackage[T1]{fontenc}
\usepackage{hyperref}
\hypersetup{
    colorlinks=true,
    linkcolor=blue,
    urlcolor=blue,
    citecolor=blue
    }

\begin{document}

\title{\textbf{Optimal regulation of quantum gate fidelity with linear-quadratic-Gaussian control} 
}% 

\author{J. P. Marceaux}
\thanks{Contact author: j.p.marceaux@berkeley.edu. Now at IonQ Inc., Boulder, CO 80302, USA}
\affiliation{%
Graduate Group in Applied Science and Technology, University of California at Berkeley, Berkeley, CA 94720, USA
}%
\affiliation{Quantum Performance Laboratory,
Sandia National Laboratories,
Livermore, CA 94550, USA}
\affiliation{Berkeley Center for Quantum Information and Computation, University of California at Berkeley, Berkeley, California 94720, USA}

\author{Akel Hashim}
\thanks{Now at Rigetti Computing, 775 Heinz Avenue, Berkeley, CA, USA 94710}
\affiliation{Quantum Nanoelectronics Laboratory, Department of Physics, University of California at Berkeley, Berkeley, CA 94720, USA}
\affiliation{Applied Math and Computational Research Division, Lawrence Berkeley National Lab, Berkeley, CA 94720, USA}

\author{Neelay Fruitwala}
\thanks{Now at QuEra, 1380 Soldiers Fields Rd, Boston MA 02135}
\affiliation{Accelerator Technology and Applied Physics Division, Lawrence Berkeley National Lab, Berkeley, CA 94720, USA}

\author{Kenneth Rudinger}
\affiliation{%
Quantum Performance Laboratory, Sandia National Laboratories, Albuquerque, NM 87185, USA
}%
\author{K. Birgitta Whaley}
\affiliation{Department of Chemistry, University of California at Berkeley, Berkeley, CA 94720, USA}
\affiliation{Lawrence Berkeley National Lab, Berkeley, CA 94720, USA}
\affiliation{Berkeley Center for Quantum Information and Computation, University of California at Berkeley, Berkeley, California 94720, USA}

\author{Kevin Young}
\thanks{Now at NVIDIA Corporation, Santa Clara, CA 95051}
\affiliation{Quantum Performance Laboratory
Sandia National Laboratories
Livermore, CA 94550, USA}

\date{\today}%

\begin{abstract}
We introduce and experimentally demonstrate an optimal control strategy to regulate quantum gate fidelity over long time periods in the presence of controllable drift. In the small-coherent-error regime, gate infidelity is well approximated by a quadratic function of the error state, so minimizing this cost with linear-quadratic-Gaussian (LQG) control is equivalent to directly optimizing gate fidelity. Because LQG is the optimal solution to quadratic-cost problems with linear dynamics and Gaussian noise, our framework yields a theoretically optimal controller for regulating quantum gate fidelity under these assumptions. We experimentally implement a variant of LQG control on a superconducting quantum processor at the Advanced Quantum Testbed to regulate single- and two-qubit gates with intermittent observations over a week. Our results show that LQG control using errors estimated by robust phase estimation (RPE) maintains high-fidelity operation while substantially reducing calibration overhead relative to standard procedures, establishing our approach as a highly efficient and broadly applicable method for long-term quantum gate stabilization.
\end{abstract}
\maketitle

\section{Introduction}

\begin{figure*}[ht]
    \centering
    \includegraphics[width=\textwidth]{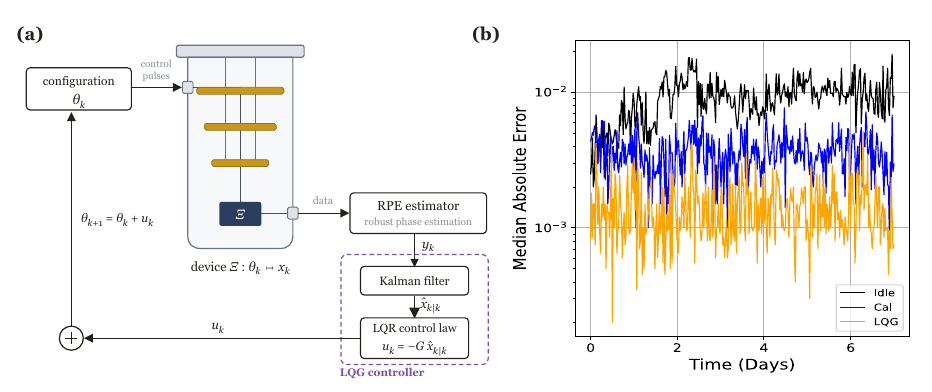}
    \caption{\textbf{Regulation loop structure and example results}. Panel (a) depicts the structure of the regulation loop. A configuration vector $\theta$, which details all calibration parameters used to drive experiments, is fed into a quantum processor (here, represented as a dilution refrigerator, though our techniques apply to any platform). The device executes a set of probe circuits, which are assumed to be RPE circuits in this work. The output data is fed into RPE analysis that infers a noisy estimate of the angle error. A Kalman filter incorporates this estimate with past estimates, and the Kalman-filtered estimate is passed through an LQR control law that feeds back into the controller. Panel (b) depicts the median absolute error in qubit frequency tuning averaged over different qubits in the device throughout a week with regulation experiments occurring every 30 minutes. This plot summarizes experimental data presented per-qubit in Sec.~\ref{sec:implementation}. We see that LQG control substantially improves over the calibration baseline while also significantly reducing the required shot overhead. Median absolute error removes sensitivity to outliers caused by TLS effects. In a fault-tolerant processor capable of mitigating device defects, median absolute error captures a relevant metric about the performance of a regulation protocol. Other metrics, such as RMS error, are corrupted by defective outliers that may be mitigated with error-correcting codes. }
    \label{fig:input_output}
\end{figure*}

Keeping gate errors in large quantum processors below quantum error-correction thresholds requires efficient regulation of large quantum systems \cite{marceaux2025efficient}. All the leading gate-based quantum platforms, including ion-trap \cite{proctor2020detecting}, neutral atom \cite{evered2023high}, superconducting \cite{vepsalainen2022improving}, and silicon-spin \cite{mkadzik2022precision}, experience drift in performance. This drift in performance is due either to \emph{incoherent} or \emph{coherent} changes in the noise. While incoherent changes are usually uncontrollable, coherent changes in the noise can be compensated for if one has sufficient control. In this work, we develop and demonstrate a quantum processor regulation framework based on Kalman filters \cite{kalman1960new} and linear-quadratic regulators \cite{kalman1960contributions}, i.e., linear-quadratic-Gaussian (LQG) control \cite{anderson1990optimal}. We argue that this is the optimal solution to the quantum processor regulation problem under our stated approximations. 

It is useful to divide a device calibration problem into two regimes: initialization and regulation. In the initialization phase, a sequence (most conveniently represented as a directed acyclic graph \cite{dag_calibration}) of subprocesses optimizes subsets of the configuration parameters $\theta$, resulting in the initial optimum. In the regulation phase, periodic probe experiments are performed to estimate device errors, and a control law updates the configuration parameters during device operation. The probe experiments could generally be any set of quantum circuits and accompanying data, including stabilizer extraction circuits in quantum error correction \cite{sivak2026reinforcementlearningcontrolquantum}, but certain circuits will be better probes than others. Deep circuits with periodic structure, such as those used in gate set tomography (GST) \cite{nielsen2021gate} and robust phase estimation (RPE) \cite{kimmel2015robust}, enable Heisenberg-like scaling in estimate accuracy, providing estimates that are very sensitive to low-level device errors.

Our interest in this work shall be exclusively in the regulation problem. In this context, we assume an initial configuration vector that represents an approximately optimal configuration obtained by initial calibration experiments. An LQG controller is then applied periodically with a specified delay. In our experimental implementation, we regulate the device every 30 minutes. After the delay interval has passed, a set of probe experiments are performed on the device, a small \footnote{Here, small is in comparison with the number of shots required for the initial calibration of the device. The number of shots in this work is not optimal. Bayesian techniques such as those in Ref.~\cite{hurant2024few} will provide shot-optimal protocols.} number of shots are taken, an estimate of the system error is formed, and a control law is applied. 

While we claim optimality under general assumptions, these assumptions are usually only approximately true in practice. For example, drift may not be Gaussian, and out-of-model effects may be present. Nevertheless,  LQG control is usually an excellent starting place for developing bespoke model-based control techniques. In our experimental demonstrations, we show how LQG control forms a useful framework to build more sophisticated closed-loop control techniques. We deploy a simple variant of LQG control that dramatically outperforms standard calibration techniques. 

This manuscript is divided into two parts: (1) a theoretical treatment of the assumptions of optimality and associated methods and (2) an experimental demonstration of the technique. We argue that each assumption that we make is a reasonable approximation for a decently functioning, gate-based quantum processor. Our methods include robust phase estimation (RPE), Kalman filters, linear-quadratic regulators, and linear model estimation. We derive a general control algorithm that we specialize to phase-based regulation of single-qubit and two-qubit gates. Our technique is broadly applicable to any gate-based quantum processor. Table~\ref{tab:notation} in Appendix~\ref{sec:notation} summarizes the notation used throughout the manuscript.

\section{Optimal regulation of gate fidelity}\label{sec:fidel_opt}

We propose a regulation protocol to maintain quantum performance in the presence of drift and argue that this protocol is optimal under a set of assumptions that approximately hold in a broad set of circumstances. Explicitly, we assume the following: 
\begin{enumerate}
    \item The errors can be represented as completely positive trace-preserving (CPTP) maps with parameters $x$
    \item The error state is observable up to Gaussian observation noise
    \item The error state drifts under Gaussian process noise
    \item The system is controllable by the updates $u$. 
    \item The control updates $u$ affect the error state $x$ through a linear model $B$, as $x \mapsto x + Bu$. 
    \item The cost function $J$ is a quadratic function of the error state $x$. 
\end{enumerate}
When these assumptions are true, then the optimal control law to regulate the error state $x$ given noisy observations of the coherent errors is the LQG controller proposed in this work. We motivate each of these assumptions in the following subsections. 

\subsection{Error models}

The LQG control formulation introduced in this work regulates an error state $x$ that describes the errors present in a quantum processor. This formulation is very general, and the parameters of the vector $x$ can describe any number of error processes in the processor. Concretely, each gate $\mathcal{G}(x)$ in the processor may be parameterized by the error state, so $x$ represents perturbations from the target operation of the gate $\tilde{\mathcal{G}}$. When $x=0$, then we recover the target $\mathcal{G}(0) = \tilde{\mathcal{G}}$. 

When constructing explicit noise models, one has some freedom in the choice of representation. The parameters $x$ could correspond to literal perturbations to the target Hamiltonian. However, it is more convenient \cite{blume2022taxonomy} to parameterize the residual error map 
\[
    \mathcal{R}(x) = \mathcal{G}(x) \tilde{\mathcal{G}}^{-1}.
\]
When the errors are small, the residual error map is near the identity, and it can be uniquely described by the exponential of a post-gate \textit{error generator} \cite{blume2022taxonomy, marceaux2025efficient}. In this way, we model a noisy gate as
\begin{equation}\label{eq:gate_error_gen}
    \mathcal{G}(x) = \exp\left( x \cdot L\right) \tilde{\mathcal{G}}
\end{equation}
where $L$ is a vector of matrix basis elements. We may consider a representation either as unitary gates or as CPTP quantum channels \cite{watrous2018theory}. In the case of quantum channels, we can use a canonical basis provided in \cite{blume2022taxonomy} or the Gaussian model described in \cite{marceaux2025efficient}. 

As we have said, one typically separates coherent error effects from incoherent effects. Incoherent error effects are usually uncontrollable, so we ignore these and focus on coherent effects, which can be efficiently estimated with phase estimation. However, our methods would naturally extend to incoherent effects given a good estimator and control method. 

\subsection{Observation techniques}\label{subsec:observation}

One may abstract the calibration problem as an input-output control problem, per Fig.~\ref{fig:input_output}. In this formulation, all the calibration parameters of the device -- of which there may be a very large number -- are represented as a single configuration vector $\theta$. Running the device with a fixed configuration $\theta$ implies a mapping to a physical gate set. Due to inherent noise in quantum devices, the map from a configuration to gate actions is always an approximate implementation of the target operation. The errors in the implementation can be systematic (e.g., miscalibrations) or stochastic (e.g., due to device limitations, such as two-level fluctuators in materials, jitter in drive channels, etc.).
The device calibration problem can thus be understood as minimizing a map $\Xi$ from configuration parameters $\theta$ to controllable error parameters $x$. 

The errors affect the operations of gates and may be learned by observing the measurement statistics produced by running different quantum circuits. Tomographic techniques, such as GST, provide a complete solution to the learning problem, but the overhead required is substantial. Instead of complete reconstruction of all incoherent and coherent errors, more efficient estimation techniques may be employed to learn only coherent gate errors and even isolate particular coherent errors. RPE is the canonical example of such a technique. In practice, RPE experiments may be understood as a subset of gate set tomography circuits that maximally amplify coherent error effects. In this work, we assume RPE as our observation technique, yet LQG could equally be applied using other error estimation techniques. We describe the RPE estimation technique in more detail in our Methods section below. 

The assumption of Gaussian observation noise required for optimality of LQG is the statement that an estimator's estimate $\hat{x}$ of the underlying state $x$ is Gaussian-distributed about the true state, $\hat{x} \sim \mathcal{N}(x, R)$ for some covariance $R$. In practice, this assumption need not rigorously hold for good performance of LQG control. Nevertheless, we expect that this assumption holds for standard RPE estimators with sufficient shot count, which we have verified with numerical simulation \cite{marceaux2025efficient}. A practical choice for the observation uncertainty $R$ is a diagonal matrix with elements 
\begin{equation}\label{eq:R_cov}
     R_{jj} = \left( \frac{\pi}{l_{\text{max}} \sqrt{N_{\mathrm{s}}}}\right)^2
\end{equation}
where $l_{\text{max}}$ is the maximum consistent depth \cite{russo2021consistency} of the RPE experiment and $N_{\mathrm{s}}$ is the number of shots. If different RPE experiments used to measure different elements of $x$ use different depths and shots, then $R$ should be adapted to reflect this. This uncertainty estimate comes from the standard RPE error bound \cite{kimmel2015robust} reduced by the shot uncertainty. In practice, this uncertainty may be overly pessimistic, and one may wish to further reduce $R$ by a scalar or analyze the experiment design for possible correlations. 

In this work, we assume that we directly observe the error state $x$ up to some observation noise. However, it would also be possible to apply our framework in a situation where the observations $y$ are only partial observations of the underlying state $x$, for example in streaming tomography \cite{marceaux2023streaming}.

\subsection{Drift models}

LQG control assumes that the process noise that accumulates during regulation may be approximated as Gaussian noise. In our notation, this is the statement that the underlying coherent errors $x$ evolve according to 
\[
    x \mapsto x + w
\]
for Gaussian random variable $w \sim \mathcal{N}(0, Q)$. In theory, this translates to a statement that the coherent errors in the device evolve like random walks or Brownian motion. In practice, the noise in the device may not be Brownian. For example, there may be noise effects with long memory times (e.g., 1/f noise). Even if non-Gaussian processes dominate, a Gaussian model of the noise is often effective when the noise is continuous and the observation interval is sufficiently short. This effectiveness is due in part to two observations: 1) the Gaussian model is the maximum entropy model when only the mean and covariance of a process is known, and 2) over sufficiently short time intervals, continuous noise can be described by a linear model in time. 

One of the most detrimental effects on the assumption of Gaussian drift models is \textit{jump processes}. Unlike continuous noise processes, jump processes cannot be broken into linearized time intervals; the jump introduces a discontinuity. Nevertheless, we have found that LQG control can mitigate jump processes to some degree, and further work should investigate variations on LQG to deal with TLS effects.%

The choice of the drift covariance $Q$ used in the LQG controller is one of the most difficult parts of LQG controller deployment. A practitioner has two choices: estimate $Q$ with prior measurements or treat $Q$ as a hyperparameter and optimize over experiments on the device. In the first case, one collects many observations without (or with) control updates and analyzes the statistics of the measurements. In the latter case, one picks a $Q$, deploys a controller, and varies over $Q$ to minimize a cost function of the residual error between the predicted and observed errors over time.

\subsection{Control model linearization}

A linear relationship between configuration updates and estimated calibration error parameters generally holds when control \textit{updates} are constrained to a sufficiently small region of configuration space. To see this, consider an input-output model
\begin{equation}
    x = \Xi(\theta). 
\end{equation}
We remind the reader that $x$ is the error state, $\theta$ is a configuration vector, and $\Xi$ is the model. An additive control update to $\theta$ maps $x \mapsto \Xi(\theta + u)$. Assuming that $\Xi$ is continuous and differentiable, one may write 
\begin{equation}
    \Xi(\theta + u) \approx x + B u 
\end{equation}
where $B$ is the Jacobian of the device model with respect to the control changes (at a fixed point in time). $B$ may either be known from physical considerations or estimated as discussed in our methods section. 

The discussion above shows that linear control models are generally good approximations in the regime of regulation, where $x$ does not grow too large so that the required control updates $u$ are always small. In practice, one can often motivate the assumption of a linear model with physical considerations. For example, drive amplitude is linearly related to Rabi rate and drive detuning is linearly related to gate phase error. 

\subsection{Controllability}

Controllability describes the ability of a set of control actions to fully rectify all possible errors in a model. Formally, a system is controllable if one state can be taken to any other state with a composition of control actions. In our notation, this is the statement that any error state $x$ can be taken to any other error state $x'$. This requirement implies that for any $x$ there exists a $u$ such that $x' = x + B u$, which means that $B$ has a right inverse. 

Controllability is actually used in a more general sense than required for this work. In practice, we only need that the system be regulable, i.e., that any error state $x$ can be reduced to 0 with a sequence of control actions. This is a subtle but useful distinction. In practical quantum calibration problems, these statements translate into the requirements that there exist control changes that can fix observed errors. 

\subsection{Quadratic cost functions}

What cost function is most appropriate for gate calibration? In the context of quantum gate operation, the natural cost function is gate fidelity \cite{hashim2025practical}, and in the context of efficient optimization, we are naturally led to consider quadratic cost on errors. In fact, there is an elegant connection between gate fidelity and squared coherent errors that motivates quadratic cost in estimated RPE phases. In short, we invoke the fact that infidelity is a quadratic function of coherent errors \cite{hashim2025practical}, as we briefly re-derive below. Our arguments apply generically to an arbitrary quantum gate set designed to implement a set of unitary operations. However, for ease of expression, we shall consider a particular gate $\mathcal{G}$ in the gate set. 

As in Eq.~\ref{eq:gate_error_gen}, consider a noisy gate $\mathcal{G}(x)$ and write the target gate $\tilde{\mathcal{G}}$. Then, the process fidelity of the gate may be written
\begin{align*}
    \mathcal{F}\left(\mathcal{G}(x) \right) &= \frac{1}{d^2} \Tr\left( \mathcal{G}(x) \tilde{\mathcal{G}}^{-1} \right) \\ &=\frac{1}{d^2} \Tr\left( \exp\left( x \cdot L \right) \right)
\end{align*}
where $L$ represents coherent errors in a process matrix representation. Since the Lie algebra of coherent errors is traceless, it follows that
\[
    \Tr\left( \exp\left( x \cdot L \right) \right) = d^2 + \frac{1}{2} \Tr \left( x \cdot L \right)^2 + ...
\]
Furthermore, using the normalization of \cite{blume2022taxonomy}, $\Tr[L_i L_j] = -2d^2 \delta_{ij}$. It follows that $\Tr \left( x\cdot L \right)^2 = - 2d^2 |x|^2$. Thus, in the presence of small errors $|x| \ll 1$: 
\begin{equation}
      \mathcal{F}\left(\mathcal{G}(x)\right) \approx 1 - |x|^2.
\end{equation}
Finally, the infidelity of the gate is approximately 
\begin{equation}
    \mathcal{I}\left(\mathcal{G}(x)\right) \approx |x|^2. 
\end{equation}

\section{Methods}\label{sec:methods}

Our technique employs an RPE estimator and an LQG controller. An LQG controller consists of a Kalman filter and an LQR control law. To deploy an LQR control law, one must have a good control model $B$. We describe these methods below and synthesize a control algorithm for quantum gate regulation. 

\subsection{Robust phase estimation}\label{subsec:param_estimation}

RPE infers the eigenvalues of a unitary representation of a quantum gate. The procedure involves running a pair of circuit sequences to measure the cosine and sine (or in-phase and quadrature) components of a complex signal that oscillates as the difference between two of the unitary's eigen-phases. Here, an eigen-phase is defined as the logarithm of the corresponding eigenvalue. Explicitly, to measure the eigen-phase difference $\lambda_{ab} := \phi_b - \phi_a$, where $\phi_a, \phi_b$ are eigen-phases that correspond to eigen-states $\ket{\psi_a}, \ket{\psi_b}$, prepare an in-phase state 
\begin{equation}
    \ket{\mathrm{I}_{ab}} = \frac{\ket{\psi_a} + \ket{\psi_b}}{\sqrt{2}}
\end{equation}
and a quadrature state
\begin{equation}
    \ket{\mathrm{Q}_{ab}} = \frac{\ket{\psi_a} + i\ket{\psi_b}}{\sqrt{2}}. 
\end{equation}
Next, define in-phase and quadrature measurement probabilities obtained by measuring $\ket{I_{ab}}$ after $l$ applications of the unitary
\begin{equation}\label{eq:p_I}
    p^{\mathrm{I}}_{ab}(l) = |\bra{\mathrm{I}_{ab}} U^l \ket{\mathrm{I}_{ab}}|^2
\end{equation}
and 
\begin{equation}\label{eq:p_Q}
    p^{\mathrm{Q}}_{ab}(l) = |\bra{\mathrm{I}_{ab}} U^l \ket{\mathrm{Q}_{ab}}|^2. 
\end{equation}
Furthermore, define in-phase and quadrature expectations
\begin{equation}
    \langle \mathrm{I} (l) \rangle = 1 - 2 p^{\mathrm{I}}_{ab}(l)
\end{equation}
and 
\begin{equation}
    \langle \mathrm{Q} (l) \rangle = 1 - 2 p^{\mathrm{Q}}_{ab}(l). 
\end{equation}
It follows that for signal $s_{ab}(l) = \langle \mathrm{I}(l) \rangle + i \langle \mathrm{Q}(l) \rangle$, one has
\begin{equation}
    s_{ab}(l) = e^{- l (\gamma_{ab} + i \lambda_{ab})}
\end{equation}
where $\lambda_{ab}$ is the desired eigen-phase difference and $\gamma_{ab}$ is an exponential decay constant. One way to estimate $\lambda_{ab}$ is
\begin{equation}
    \lambda_{ab} = \frac{i \log s_{ab}(l)}{l}. 
\end{equation}
To deal with branches of the complex logarithm, we unwind deeper estimates with those obtained at shorter depths. A deterministic strategy to ensure that the branch cuts can be resolved is to pick depths according to a base-2 logarithmic interval, as powers of 2, e.g., (1, 2, 4, 8, 16, ...). While we prefer the complex logarithm for its theoretical simplicity, the usual RPE estimator is given in terms of the arctangent function \cite{kimmel2015robust}. 

We may define in-phase and quadrature circuit sequences for each pair of eigen-phases in the unitary. Collecting a sufficient set of phase differences then allows us to infer the eigen-phases $\phi$ from the experimentally measured phase differences $\lambda$ by inverting a system of linear equations \cite{rudinger2025heisenberg}. Given estimates of the model eigen-phases $\phi$, we finally infer the model error parameters $x$ based on the specific definition of the model. 

The eponymous \textit{robustness} of RPE ensures that the phase estimations $\lambda$ are accurate even in the presence of errors in the state-preparation and measurements or from decoherence \cite{kimmel2015robust}. Generally, the protocol allows for additive errors $\zeta^\mathrm{I}(l)$ and $\zeta^\mathrm{Q}(l)$ to the in-phase and quadrature probabilities $p^{\mathrm{I}}(l)$ and  $p^{\mathrm{Q}}(l)$ of Eqs. \ref{eq:p_I} and \ref{eq:p_Q}. It can be shown \cite{russo2021consistency} that if $|\zeta(l)| < \sqrt{3/32}$ for all $l < l_{\text{max}}$ for both in-phase and quadrature series, then RPE will successfully produce an estimate of the true $\lambda$ with an error that is bounded according to $\pm\pi/(2l_{\text{max}})$, where $l_{\text{max}}$ was the longest probe depth, and there exist techniques to validate this requirement in practice and identify the deepest trusted depth for the estimator. As we noted in Sec.~\ref{subsec:observation}, the maximum error bound $\pm\pi/(2l_{\text{max}})$ provides a rather coarse estimate of RPE's uncertainty and does not account for the reduction in uncertainty from taking more shots. 

\subsection{Kalman filtering}

Quantum processors are known to drift over time \cite{proctor2020detecting}, so the optimal configuration parameters $\theta^*$ at a specific point in time may not be optimal at a later instance. If the drift in the device is not too large, then one can incorporate prior information to reduce the experimental overhead required for good estimates of calibration errors $x$ and more efficient calibration routines. In other words, one regulates performance by quick, intermittent recalibrations with shared context. This formulation naturally leads to Bayesian optimization techniques \cite{simon2006optimal}. In particular, if the noise in the device can be approximated as Gaussian, which is usually a good approximation if the time between observations is not too large, then Kalman filters emerge as an optimal estimation approach. We noted in Sec.~\ref{sec:fidel_opt} that Gaussian noise is often an effective model for noise in RPE estimators, and we provided an estimate of the uncertainty based on the deepest consistent RPE depth and number of shots in Eq.~\ref{eq:R_cov}. 

In our experimental demonstrations, we apply a limited version of Kalman filters with direct observations of the state. However, our framework applies in the general case, so we provide the general treatment. 

A Kalman filter is a Bayesian estimation technique that produces an expected value and uncertainty of a random variable with noisy observations. The state $x$ may generally be subject to Gaussian process noise with mean $0$ and covariance $Q$. The observations $y$ are also random variables that are assumed to be distributed as Gaussians with mean $x$ and covariance $R$. Kalman filters generally apply over sequences of temporally spaced observations $y_1, y_2, \dots, y_k$ of an evolving state $x_1, x_2, \dots, x_k$. 

Kalman filters assume a control model $B$, and a process model $A$. The state $x_k$ at time $k$ evolves as 
\begin{equation}\label{eq:linear_control_model}
    x_{k+1} = A x_k + B u_k + w_k
\end{equation}
where $u_k$ is the control update and $w_k$ represents Gaussian process noise, i.e., drift in the state. The theory applies generally for any process model $A$. 

In our regulation algorithm, we assume that $A$ is equal to the identity, which represents that the phases have no deterministic evolution. One could, in principle, assume a non-trivial $A$. For example, if there is a known coherent drift process or if one wishes to incorporate additional context ($A$ can be used to introduce momentum and acceleration terms for the state in classical control). 

The observation model of a Kalman filter is a random variable $y_k$ that is a noisy (and possibly partial) observation of the state $x_k$ at time $k$. It is assumed that the observations are related to the state as 
\begin{equation}
    y_k = H_k x_k + v_k
\end{equation}
where $H_k$ is an observation model (sometimes ``design matrix'') and $v_k$ represents Gaussian random observation noise. The inclusion of the temporal subscript on $H_k$ allows for partial observations that depend on the last experiment performed. In principle, $A$ and $B$ can also have temporal variation, for example if the control or process model is drifting and dual estimation is applied; see Appendix \ref{subsec:dual_estimation}. 

Given the state evolution and observation models above, along with an initial estimate $\hat{x}_0$ and covariance $P_0$, the Kalman filter produces a stream of prior state estimates $\hat{x}_{k|k-1}$ and posterior state estimates $\hat{x}_{k|k}$ that incorporate the observations and control updates \footnote{The subscript notation $\hat{x}_{k|k}$ is standard in the literature. The first subscript denotes the time instance and the second denotes the number of prior observations that are incorporated into the estimate. One can also apply smoothing to incorporate future information into past estimates, like $\hat{x}_{k|k+1}$. }. The Kalman filter update is summarized as
\begin{align}
    \hat{x}_{k|k} = \hat{x}_{k|k-1} + K_k \left( y_k - H_k \hat{x}_{k|k-1} \right)
\end{align}
where $K_k$ is the Kalman gain matrix that depends on the model uncertainties for process $Q$ and observation $R$ noise, and the initial estimate's uncertainty.

Our use of Kalman filters is to apply the estimate to filter and smooth histories of phase estimates on the device. The simplest example, which we apply in our experimental demonstrations, is direct observation of the error state via RPE. In this case, one has that $y_k = x_k + v_k$. While it may naively appear trivial to take the observations to be the error state, this is actually what allows prior observations to be incorporated into future estimates, and Kalman filters allow us to do so in an efficient way. 

One can also apply our framework when one has partial observations of the state, as in streaming tomography \cite{marceaux2023streaming}. In this case, control updates could be applied after every observation, or after sequences of observations. It would be interesting future work to develop and apply such a formulation. 

\subsection{Linear-quadratic regulation}\label{sec:calibration}

The LQR algorithm is a foundational technique in classical control. The linear-quadratic assumptions of LQR theory involve: 1) a linear system model and 2) a quadratic cost on the errors $x$ and the controls $u$. When these assumptions are satisfied, then the LQR control law is the \textit{optimal} controller that minimizes the cost. An LQR controller may be deployed in discrete or continuous time and with a finite or infinite horizon. LQR theory has been developed extensively, with numerous generalizations. Building out the framework for LQR control is usually a good first step in developing sophisticated controllers tailored to the specifications of a particular system. Here, we avoid delving too deeply into the theory of LQR and only summarize our basic usage. 

In this manuscript, we work in discrete time to reflect the discrete action of control updates $u$ on the error state $x$ given in the linear model Eq.~\ref{eq:linear_control_model}. We furthermore work with the infinite-horizon LQR formalism (see Appendix \ref{sec:lqg_x90}). The discrete-time, infinite-horizon LQR cost is
\[
    J_{\text{LQR}} = \sum_{k = 1}^\infty x_k^T N x_k + u_k^T M u_k. 
\]
If one assumes that the action of control updates is linear in the error state, i.e., that 
\begin{equation}
    x_{k+1} = x_k + B u_k
\end{equation}
for control model $B$, then the optimal control law is 
\begin{equation}\label{eq:control_law}
    u_k = - G \hat{x}_k
\end{equation}
where $\hat{x}_k$ is an estimate of the error state and $G$ is the infinite-horizon LQR gain, defined in the next paragraph. The gain $G$ softens the action of the controller and attempts to prevent over-correction of the state. In the case of certain control without cost and trivial $B$, $G$ is the identity matrix. 

The key result of the theory of LQR control is that the gain $G$ that minimizes the discrete-time, infinite-horizon cost $J_{\text{LQR}}$ under the linear model of Eq.~\ref{eq:linear_control_model} is: 
\begin{equation}
    G = (M + B^T S B)^{-1} B^T S, 
\end{equation}
where $S$ is the unique positive definite solution of the discrete-time algebraic Riccati equation (DARE): 
\begin{equation}
    S = S - SB (M + B^T S B)^{-1} B^T S + N. 
\end{equation}
This result is one of the most important in classical control theory. Sec. \ref{sec:implementation} provides details on how to apply this result to regulate the fidelity of a quantum gate set. 

\subsection{Control model estimation} 

The simplest approach to estimating $B$ is linear regression. This approach is not suitable for real-time regulation. However, a batched estimation of $B$ can be useful as an initial exploration step to ensure the linear assumption or otherwise to learn device parameters such as qubit-drive coupling rates. Furthermore, understanding the regression structure required to estimate $B$ is a necessary first step to derive a Kalman filter for this problem. 

The problem of estimating $B$ can be formulated as an optimization problem with a cost function 
\begin{equation}\label{eq:B_cost}
    J(B) = \sum_{k} |x_{k+1} - (x_k + B u_k) |^2
\end{equation}
where $x_k$ may be estimated at each step with RPE. The optimal $B$ that minimizes the cost is the control model that best fits the trajectory of $x$ given a sequence of control actions $u$. The specific control actions may be selected according to various different strategies, including selecting $u$ on a grid or by sampling Gaussian random variables. 

We may reformulate the cost function Eq.~\ref{eq:B_cost} as a linear regression problem. Let $\eta$ be a column vector of vertically-stacked innovations:
\begin{equation}
    \eta = \begin{bmatrix}
        x_{k+1} - x_k \\
        x_k - x_{k-1} \\
        \vdots \\
        x_{2} - x_1
    \end{bmatrix}. 
\end{equation}
Furthermore, let $\mathcal{U}_k = \mathbbm{1}_m \otimes u_k^T$  (see \footnote{ $\mathbbm{1} \otimes u_k^T$ is the tensor product of an identity matrix and a row vector, which is a rectangular matrix with rows that contain $u_k$ padded by 0's, as $\mathbbm{1}_m \otimes u_k^T = \begin{bmatrix} u_k & \vec{0} &... & \vec{0} \\ \vec{0} & u_k  & ... & \vec{0} \\ \vdots \\  \vec{0} & \vec{0} & ... & u_k   \end{bmatrix}$}) where $m$ is the length of $x$ and $\mathbbm{1}_m$ is an $m \times m$ identity matrix, so that $\mathcal{U}_k \vec{B} = B u_k$, where $\vec{B}$ is a vectorized form of the matrix $B$. Finally, define $\mathcal{U} = \bigoplus_k \mathcal{U}_k$. It follows that 
\begin{equation}
    \eta = \mathcal{U} \vec{B}. 
\end{equation}
In this way, we may estimate $\vec{B}$ as $\mathcal{U}^{+} \eta$ (here $+$ denotes pseudo-inverse) for a sufficiently large number of control actions so that $\mathcal{U}$ has a pseudo-inverse. 

\subsection{Algorithm}

With our methods, we synthesize a generic regulation algorithm for quantum processors presented in Alg.~\ref{alg:lqg}. This algorithm applies generically across quantum platforms and assumes only an initial device calibration, a control model, and an RPE estimation protocol. In our experimental demonstrations in the next section, we deploy a slight variation on this algorithm, using multiple RPE+Kalman iterates per control update (see Appendix \ref{sec:lqg_x90}). This was done to compensate for imperfect model parameters $Q, R, N, M$, which would require more extensive hyperparameter optimization.

\begin{algorithm}
\caption{RPE-based LQG regulation of a quantum gate set}
\label{alg:lqg}
\vspace{2pt}\hrule height 0.4pt \vspace{6pt}
\begin{algorithmic}[1]
\Require Control model $B$;
         drift covariance $Q$;
         observation covariance $R$;
         LQR cost matrices $N \succeq 0$, $M \succ 0$;
         initial configuration $\theta_0$;
         initial estimate $\hat{x}_0$ with covariance $P_0$;
         regulation interval $\tau$

\Statex
\Statex \textit{--- Offline: LQR gain (once, before deployment) ---}
\State Solve the DARE for $S$:\quad
       $S = S - S B \left(M + B^\top S B\right)^{-1} B^\top S + N$
\State $G \gets \left(M + B^\top S B\right)^{-1} B^\top S$
       \Comment{infinite-horizon LQR gain}

\Statex
\Statex \textit{--- Online regulation loop ---}
\State $\hat{x} \gets \hat{x}_0$, \; $P \gets P_0$, \;
       $\theta \gets \theta_0$, \; $u \gets -G\hat{x}$, \; $k \gets 0$
\While{regulating}
    \State \textsc{Wait}$(\tau)$
        \Comment{device performs computational tasks}

    \Statex \hspace{\algorithmicindent}\textit{Propagate}
    \State $\hat{x}^- \gets \hat{x} + B u$
    \State $P^- \gets P + Q$

    \Statex \hspace{\algorithmicindent}\textit{Take data}
    \State $y \gets \textsc{RPE-Observation}(\theta)$
        \Comment{estimate error state, Sec.~\ref{subsec:param_estimation}}

    \Statex \hspace{\algorithmicindent}\textit{Refine}
    \State $K \gets P^- \left(P^- + R\right)^{-1}$
        \Comment{Kalman gain}
    \State $\hat{x} \gets \hat{x}^- + K\left(y - \hat{x}^-\right)$
    \State $P \gets (\mathbbm{1} - K)\, P^-$

    \Statex \hspace{\algorithmicindent}\textit{Take action}
    \State $u \gets -G \hat{x}$
        \Comment{LQR control law, Eq.~\ref{eq:control_law}}
    \State $\theta \gets \theta + u$
        \Comment{configuration update}
    \State $k \gets k + 1$
\EndWhile
\end{algorithmic}
\vspace{6pt}\hrule height 0.8pt
\end{algorithm}

\subsubsection{Recommendations for hyperparameters}\label{subsec:Q_and_R}

Our regulation algorithm assumes hyperparameters $Q, R$ for definition of the Kalman filter and $N, M$ for definition of the LQR controller. In practice, definition of these hyperparameters is one of the most challenging aspects of control law design. We provide some general guidance below, and refer the interested reader to the literature \cite{anderson1990optimal}.

Beginning with Kalman filter hyperparameters, $Q$ describes the process drift and $R$ describes the observation uncertainty. Of these two matrices, $R$ has a simpler interpretation that is usually provided by a particular estimation technique. For example, we discussed how to define $R$ based on the uncertainty of an RPE estimator in Sec.~\ref{sec:fidel_opt}. Defining $Q$ is generally more challenging because it requires knowledge of hidden device error states. One possible approach is to collect device observations, either under free evolution or under regulated evolution, and calculate $Q$ based on autocovariances of the observations \cite{rajamani2009estimation}. Another practical approach is to treat $Q$ like an optimization parameter and vary over values of $Q$ to minimize a cost function based on residual errors $\hat{x}_{k+1|k} - \hat{x}_{k|k-1}$, which is what we did in experiment. 

Next, we address the LQR hyperparameters $N, M$. The matrix $N$ describes the cost of state errors and $M$ describes the cost of control actions. Whereas $Q, R$ in the Kalman filter have direct, physical interpretations, the LQR costs are less tangible and accordingly more difficult to set. In practice, one is concerned with relative magnitudes between elements of $N$ and $M$ rather than absolute magnitude, and one is actually free to rescale both by the same constant without changing the control law. For the single-parameter controller, this means that one is actually free to set $N=1$ and tune only $M$, for example by varying over parameters to minimize residual error. For the multi-parameter controller, Bryson's rule \cite{bryson1975applied} provides a useful guideline, and further optimization can be done to tune performance over this baseline. 

\section{Experimental Implementation}\label{sec:implementation}

We test and validate our control strategy on a superconducting quantum processor (QPU) consisting of eight transmon qubits arranged in a ring geometry hosted at the Advanced Quantum Testbed (AQT) \cite{hashim2025quasi, hashim2025efficient}.
We demonstrate stabilized qubit and gate properties over the course of a week on all eight qubits, and compare our results to natural drift and attempted stabilization using standard recalibration procedures (i.e., model-based parameter sweeps; see Appendix \ref{sec:appendix_calibration} for more details).
These experiments include stabilizing qubit frequencies using RPE-based Ramsey experiments, stabilizing amplitude and phase errors in native single-qubit gates using axis-angle RPE, and stabilizing the phases associated with the Hamiltonian generators ($ZZ$, $IZ$, and $ZI$) in a two-qubit CZ gate.
In what follows, we observe that RPE+LQG largely outperforms (i.e., provides better stabilization of system properties) standard recalibration procedures, even in the presence of clear signatures of qubits interacting with local two-level systems (TLSs) \cite{PhysRevLett.95.210503}.

\subsection{Ramsey experiment}

\begin{figure*}[th!]
    \centering
    \includegraphics[width=2\columnwidth]{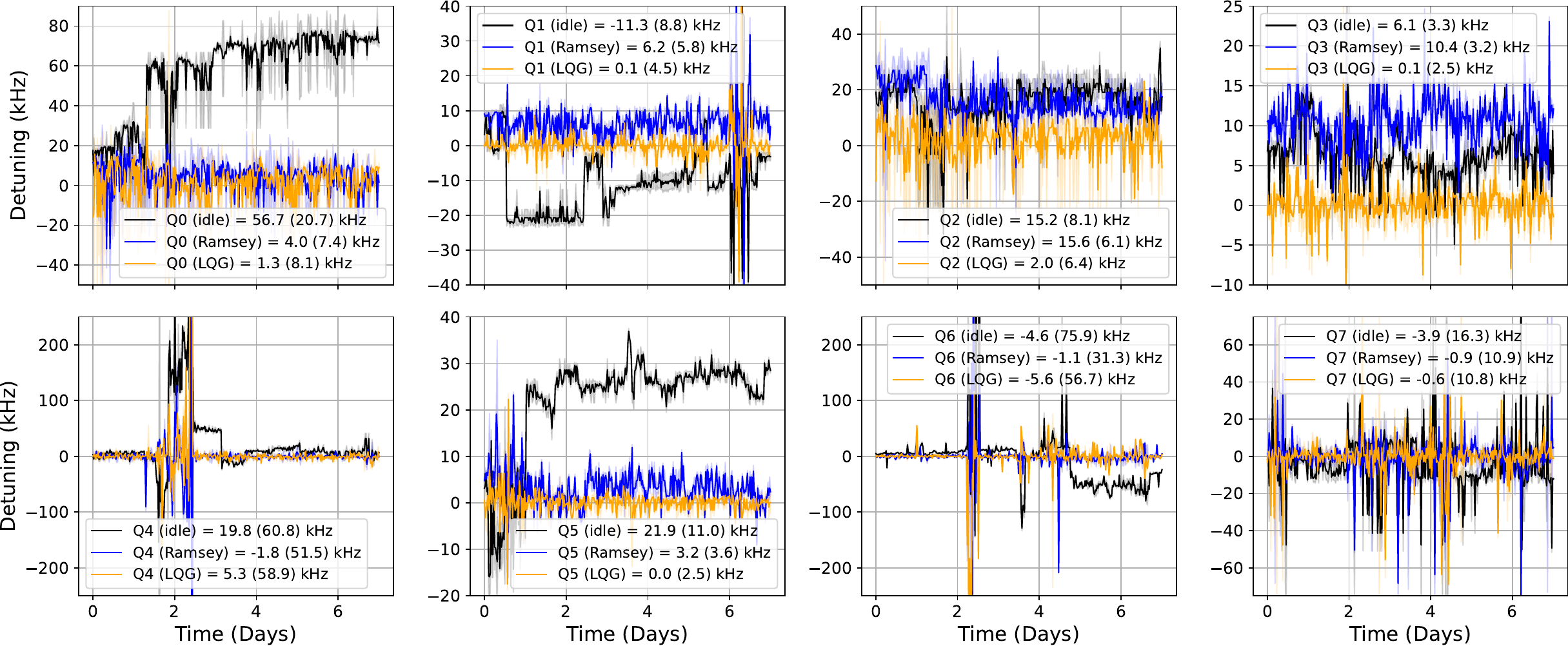}
    \caption{\textbf{Stabilizing Qubit Frequencies.}
    Qubit frequency detunings (in kHz) measured via Ramsey RPE (after the control update has been applied) every 30 minutes for 7 days. 
    We compare the idle qubit frequency detuning (black), which might drift over time, with (1) recalibration performed via a standard Ramsey experiment (blue) every 30 minutes and (2) regulation performed via LQG (purple) every 30 minutes.
    The uncertainties of the measured detunings, determined from the standard RPE uncertainty at the maximum trusted depth, appear as opaque boundaries around the measured values.
    Inset: for each qubit, we list the average detuning over the course of 7 days for the idle, Ramsey, and LQG, as well as the spread in the detuning measured as the standard deviation of the mean.
    We observe clear drift in the idle frequencies and/or the presence of interacting local TLSs (time-dependent spikes in the measured detuning).
    Regulation performed via LQG either provides better stabilization or performs equivalently to recalibration via Ramsey spectroscopy (up to uncertainty) in all qubits.
    }
    \label{fig:ramsey}
\end{figure*}

\begin{figure}[th!]
    \centering
    \includegraphics[width=0.65\columnwidth]{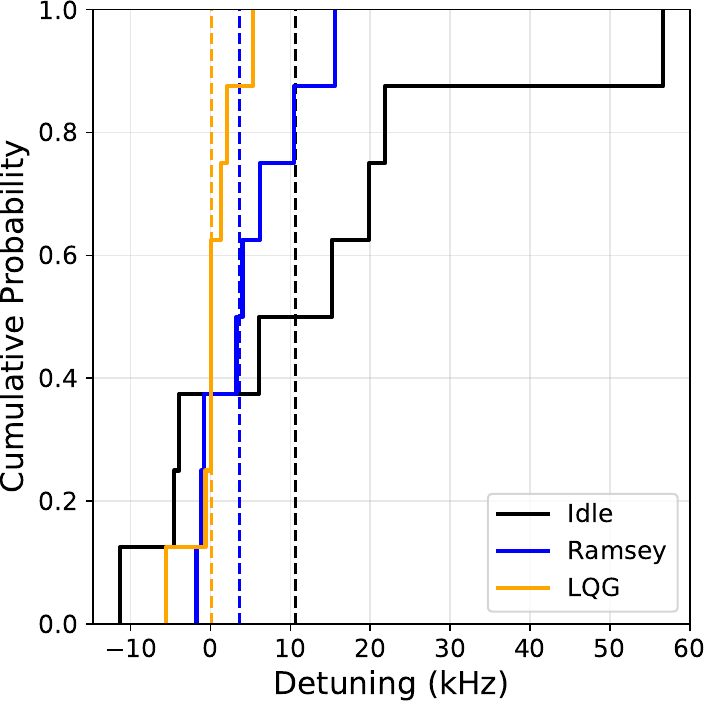}
    \caption{\textbf{CDF of Frequency Detuning.}
    The median detuning for the idle, Ramsey, and LQG experiments is 10 (13) kHz, 4 (5) kHz, and 0.07 (1) kHz, respectively.
    LQG regulation better stabilizes qubit frequency than Ramsey recalibration.
    }
    \label{fig:ramsey_cdf}
\end{figure}

In our first demonstration, we observe and compare the drift in qubit frequency on all eight qubits on our processor, with and without a control strategy, over the course of an entire week. 
Measurements of qubit frequency detuning are performed using Ramsey RPE up to a maximum depth of 4096 (where each depth consists of a 100 ns idle period) every 30 minutes. 
The measurements are performed simultaneously on alternating (even and odd) subsets of the qubits to avoid detunings due to static $ZZ$ coupling in the qubits.
We compare two control strategies: (1) recalibration of qubit frequencies using standard Ramsey spectroscopy (see Appendix \ref{sec:freq_cal}), and (2) regulation via LQG using the detuning error measured from RPE as the measured state $x_k$ at time $k$.
Both control strategies are employed every 30 minutes, prior to measuring the detuning using RPE.
The idle, Ramsey, and LQG data were taken concurrently (using separate calibrations), so there is no discrepancy in the underlying drift in system parameters (or the noise from the surrounding environment) in all three cases.

In Fig.~\ref{fig:ramsey}, we plot the idle frequency detunings (black), the Ramsey calibrated frequency detunings (blue), and the LQG-regulated frequency detunings (purple) on all eight qubits over one week, where the validation measurements are taken \emph{after} each control strategy is employed.
For each qubit, we list the average detuning (standard deviation spread in the average detuning, i.e., the dispersion) for all three cases in the legend of each subplot.
In the idle case, we observe drift in qubit frequencies of up to $\sim 200$ kHz, with some qubits returning to their originally-calibrated detunings (e.g., Q4), others remaining permanently detuned (e.g., Q0 and Q5), and others subject to extreme temporal fluctuations in qubit frequency (likely due to spurious couplings to TLSs in the surrounding environment).
When comparing the Ramsey vs.~LQG control strategies, we observe several distinct scenarios:
\begin{enumerate}
    \item Equivalent performance between Ramsey and LQG, in both average detuning and dispersion. For example, for Q7, the average measured detuning after recalibration via Ramsey is -0.9 (10.9) kHz, and the average measured detuning after regulation with LQG is -0.6 (10.8) kHz.
    \item LQG has a lower absolute mean detuning than Ramsey, but their dispersions are approximately equivalent. This is true, for example, for Q0, Q1, Q2, Q3, and Q5.
    \item Ramsey has a lower absolute mean detuning than LQG, but both have extremely large dispersions. This is true for Q4 and Q6; however, visual inspection of the data shows that the large dispersion is likely due to presence of intermittent TLSs around days 2 - 4. This data suggests that neither control strategy performs particularly well during a TLS event, rather than any strong statement about conditions under which Ramsey might outperform LQG.
\end{enumerate}

\begin{figure*}[th!]
    \centering
    \includegraphics[width=2\columnwidth]{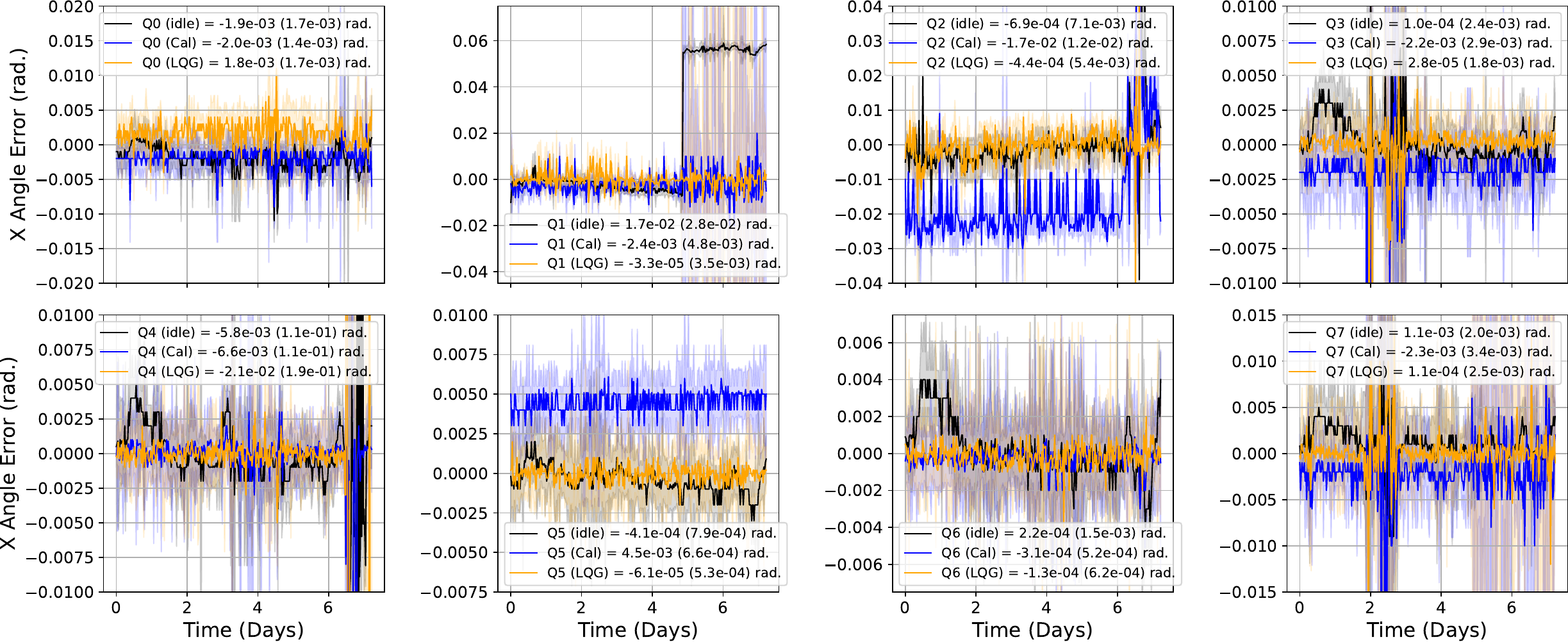}
    \caption{\textbf{Stabilizing Over-rotation Errors in Single-qubit Gates.}
    $X$ angle errors in native $X_{\pi/2}$ gates measured via axis-angle RPE (after the control update has been applied) every 30 minutes for 7 days. 
    We compare the $X$ error for an initially-calibrated gate that is allowed to ``idle'' throughout the week (black) with (1) recalibration performed via bootstrapped parameter sweeps (blue) every 30 minutes and (2) regulation performed via LQG (purple) every 30 minutes.
    The uncertainties of the measured angle errors appear as opaque boundaries around the measured values.
    Inset: for each qubit, we list the average angle error over the course of 7 days for idle, recalibration (``Cal''), and LQG, as well as the spread in the angle error measured as the standard deviation of the mean.
    We observe clear drift in the over/under-rotation error in the gate for some qubits, as well as signs of strongly-interacting TLSs (large spikes or jumps in the angle errors).
    Regulation performed via LQG either provides better stabilization or performs equivalently to recalibration via parameter sweeps (up to uncertainty) in all qubits, except for Q4 (which shows clear signs of TLSs around day 7).
    }
    \label{fig:x90_x}
\end{figure*}

\begin{figure}[th!]
    \centering
    \includegraphics[width=0.65\columnwidth]{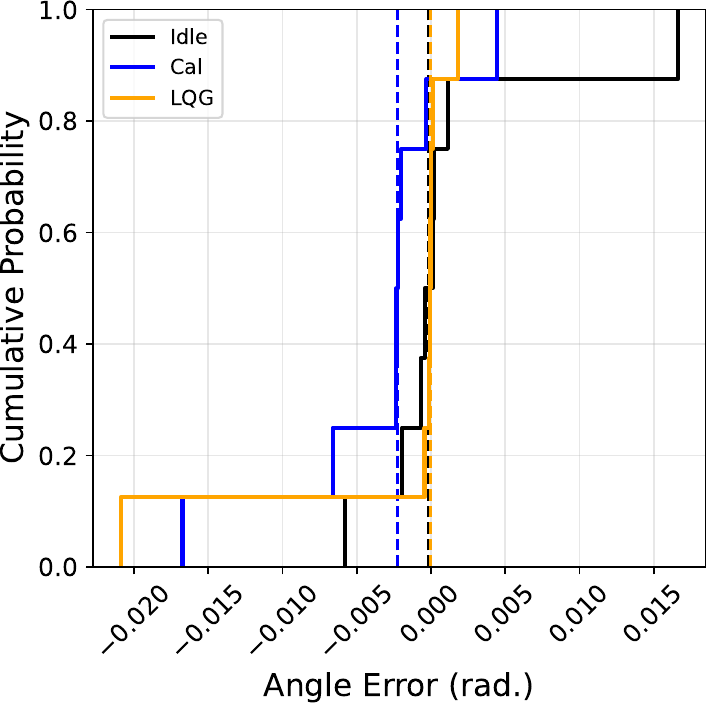}
    \caption{\textbf{CDF of $X$ Angle Errors.}
    The median $X$ angle error for the idle, recalibration, and LQG experiments is -0.1(0.9) mrad, -2(1) mrad, and -0.05(0.1) mrad, respectively.
    LQG regulation better stabilizes over/under rotations in native $X_{\pi/2}$ gates than typical recalibration sweeps, with the exception of one qubit (Q4).
    }
    \label{fig:x90_x_cdf}
\end{figure}

To further analyze the performance of idle vs.~Ramsey vs.~LQG, we plot a cumulative distribution function (CDF) of the mean detunings across all eight qubits in Fig.~\ref{fig:ramsey_cdf}.
We observe that the median detuning for the idle, Ramsey, and LQG experiments is 10 (13) kHz, 4 (5) kHz, and 0.07 (1) kHz, respectively, where the uncertainties are given in terms of the median absolute deviation.
This provides clear evidence that LQG regulation provides, on average, more robust control of qubit frequency in time across all qubits on our QPU than recalibration via standard Ramsey spectroscopy.

\subsection{$X_{\pi/2}$ experiment}

\begin{figure*}[th!]
    \centering
    \includegraphics[width=2\columnwidth]{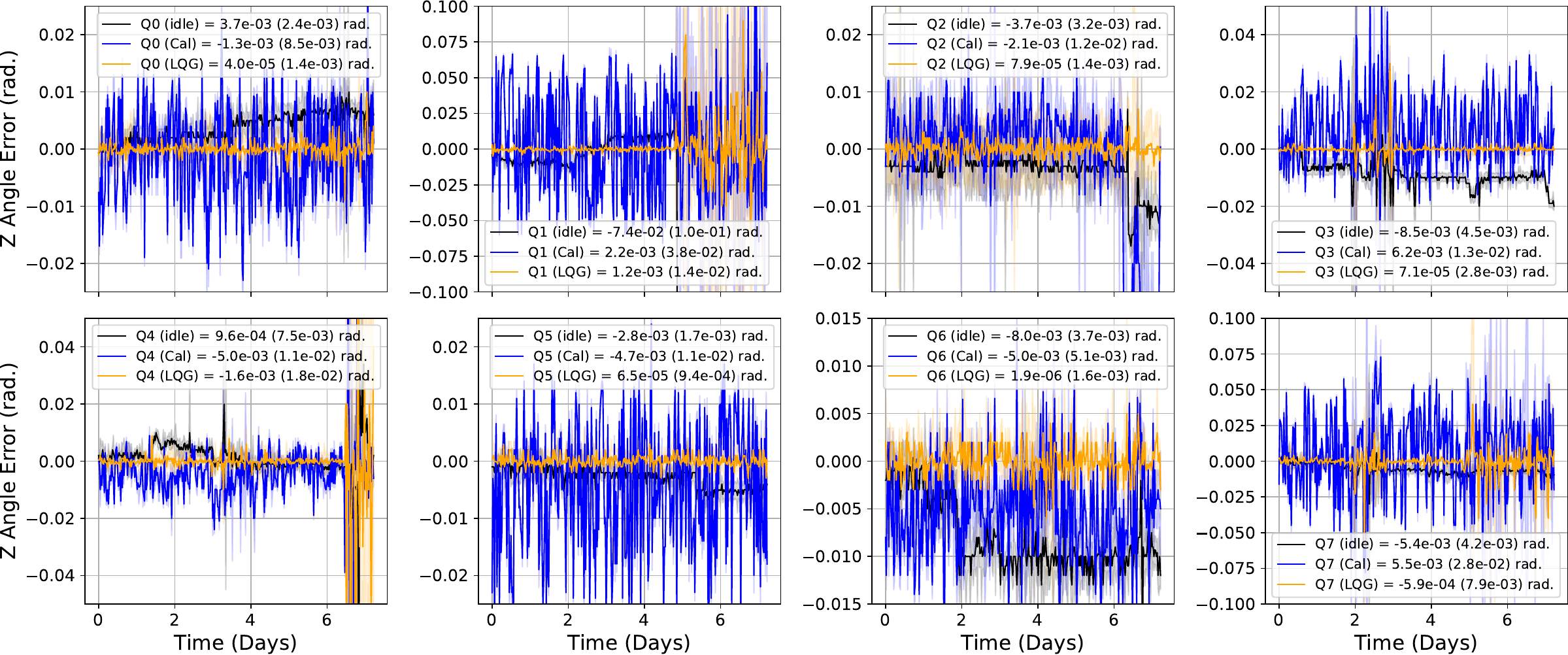}
    \caption{\textbf{Stabilizing Phase Errors in Single-qubit Gates.}
    $Z$ angle errors in native $X_{\pi/2}$ gates measured via axis-angle RPE (after the control update has been applied) every 30 minutes for 7 days. 
    We compare the $Z$ error for an initially-calibrated gate that is allowed to ``idle'' throughout the week (black) with (1) recalibration performed via a standard phase calibration experiment (blue) every 30 minutes and (2) regulation performed via LQG (purple) every 30 minutes.
    Regulation performed via LQG provides much better stabilization in time than the standard phase calibration experiment.
    }
    \label{fig:x90_z}
\end{figure*}

\begin{figure}[th!]
    \centering
    \includegraphics[width=0.65\columnwidth]{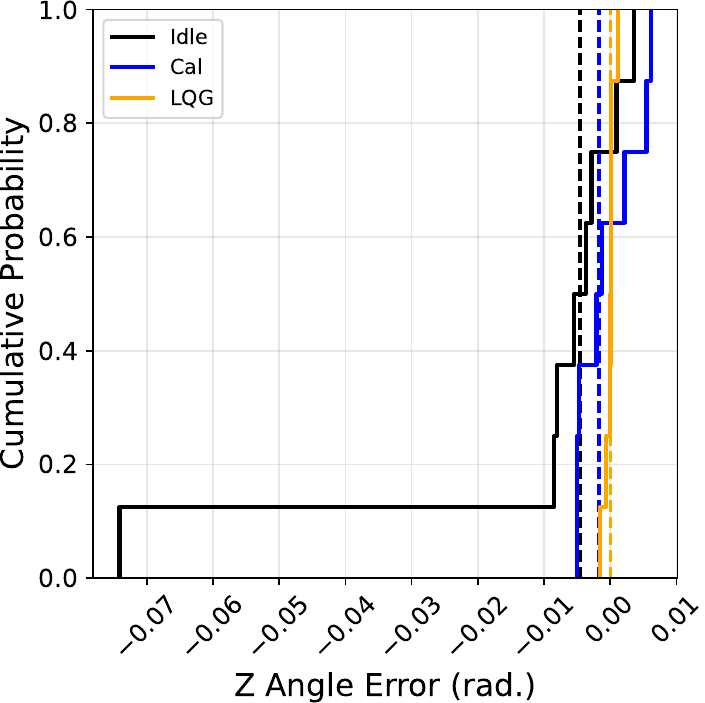}
    \caption{\textbf{CDF of $Z$ Angle Errors.}
    The median $Z$ angle error for the idle, recalibration, and LQG experiments is -5(4) mrad, -2(3) mrad, and 0.05(0.04) mrad, respectively.
    LQG regulation better stabilizes phase errors in native $X_{\pi/2}$ gates than the typical calibration experiment.
    }
    \label{fig:x90_z_cdf}
\end{figure}

In our second demonstration, we observe and compare the drift in coherent errors in native $X_{\pi/2}$ gates on all eight qubits on our processor, with and without a control strategy, over the course of an entire week. 
In general, we can parametrize two types of errors in an $X_{\pi/2}$ gate: (1) an $X$ (over/under-rotation) error, and (2) a $Z$ (phase) error.
$X$ errors arise due to a miscalibration of the total area under the curve defined by the pulse envelope; in our system, the time of the pulse is fixed at 30 ns, and the pulse amplitude is used to control the rotation angle.
$Z$ errors arise due to either a frequency detuning in the carrier frequency of the physical pulse and/or an AC Stark shift in the qubit frequency caused by the pulse itself.
These are typically accounted for in calibration using Derivative Removal by Adiabatic Gate (DRAG) calibration \cite{Motzoi2009, gambetta2011analytic, Hyypp2024} or virtual $Z$ gates \cite{McKay2017}; we use the latter approach, which gives us a one-to-one mapping between the calibrated virtual phase and the phase error in the gate (see Appendix \ref{sec:x90_phase_cal}).

Measurements of $X$ and $Z$ errors in the native $X_{\pi/2}$ gates are performed using axis-angle RPE \cite{Rudinger2017} up to a maximum depth of 512 every 30 minutes. 
The measurements are performed simultaneously on alternating (even and odd) subsets of the qubits to avoid contamination of angles and phases due to classical microwave crosstalk and quantum $ZZ$ crosstalk (controlling these error sources is equally important, but beyond the scope of this experiment, which is focused on controlling and optimizing parameter drift in time).
We compare two control strategies: (1) recalibration of $X_{\pi/2}$ amplitude and phase using standard bootstrapped parameter sweeps (see Appendix \ref{sec:x90_cal}), and (2) regulation via LQG using the $X$ and $Z$ angles measured from axis-angle RPE as the measured state $x_k$ at time $k$.
Both control strategies are employed every 30 minutes, prior to measuring the angle errors using RPE  (see Fig.~\ref{fig:x90_x}) \footnote{
Qubit frequencies are also recalibrated prior to recalibrating the gate parameters.
}.
Similar to the Ramsey experiment, the idle, recalibration, and LQG data were taken concurrently \footnote{
Here, ``idle'' refers to the case where the $X_{\pi/2}$ gate is calibrated at the beginning of the week and allowed to naturally drift over the course of the week.
}.

In Fig.~\ref{fig:x90_x}, we plot the idle $X$ angle errors (black), the $X$ angle errors after recalibration using parameter sweeps (blue), and the LQG-regulated $X$ angle errors (purple) on all eight qubits over one week.
As before, there are various different amounts of drift present in the idle case for different qubits.
One important comparison to make is that in all cases but one (Q4), the absolute value of the mean $X$ angle error for LQG regulation is lower than that after recalibration.
This is reflected in Fig.~\ref{fig:x90_x_cdf}, where we plot the CDF of the mean $X$ angle error across all eight qubits for the three different cases.
We observe that, in general, LQG regulation more tightly constrains the $X$ angle errors about zero, with the exception of one outlier. 
This is likely due to the fact that this outlier (Q4) experienced a clear TLS event just before day 7, which largely skews the result.
Across all qubits, the median $X$ angle error for the idle, recalibration, and LQG experiments is -0.1(0.9) mrad, -2(1) mrad, and -0.05(0.1) mrad, respectively.

\begin{figure*}[th!]
    \centering
    \includegraphics[width=2\columnwidth]{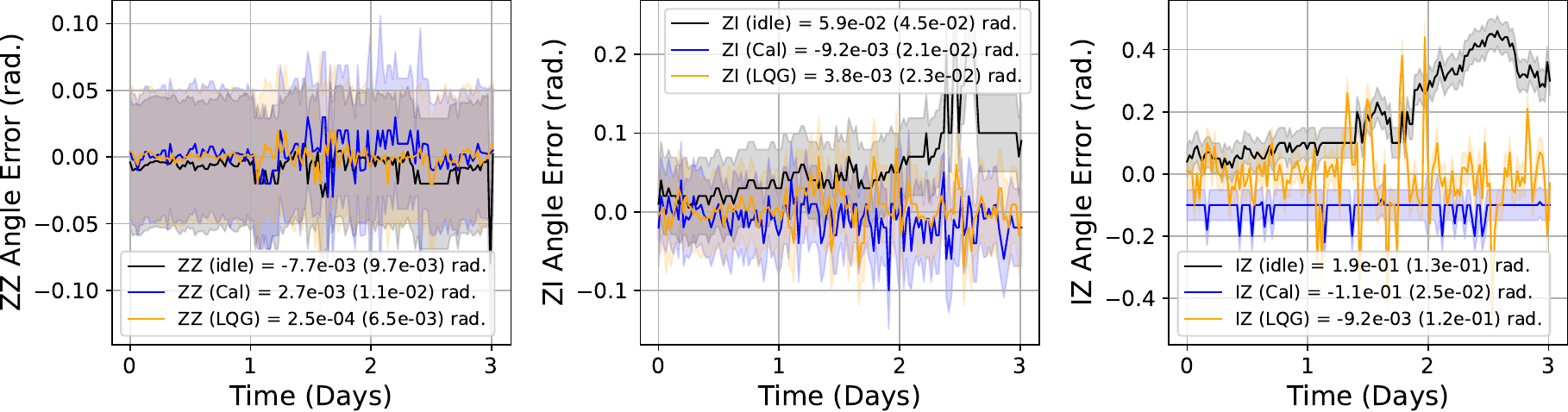}
    \caption{\textbf{Stabilizing Unitary Errors in Two-qubit Gates.}
    $ZZ$, $ZI$, and $IZ$ angle errors in our native CZ gate measured via CZ RPE (after the control update has been applied) every 30 minutes for 3 days. 
    We compare the angle errors for an initially-calibrated gate that is allowed to ``idle'' throughout the three days (black) with (1) recalibration performed via standard calibration experiments \cite{mitchell2021hardware} (blue) every 30 minutes and (2) regulation performed via LQG (purple) every 30 minutes.
    Regulation performed via LQG provides better stabilization (on average) in time than the standard calibration experiments for all three generator phases.
    }
    \label{fig:cz}
\end{figure*}

\begin{figure}[th!]
    \centering
    \includegraphics[width=0.65\columnwidth]{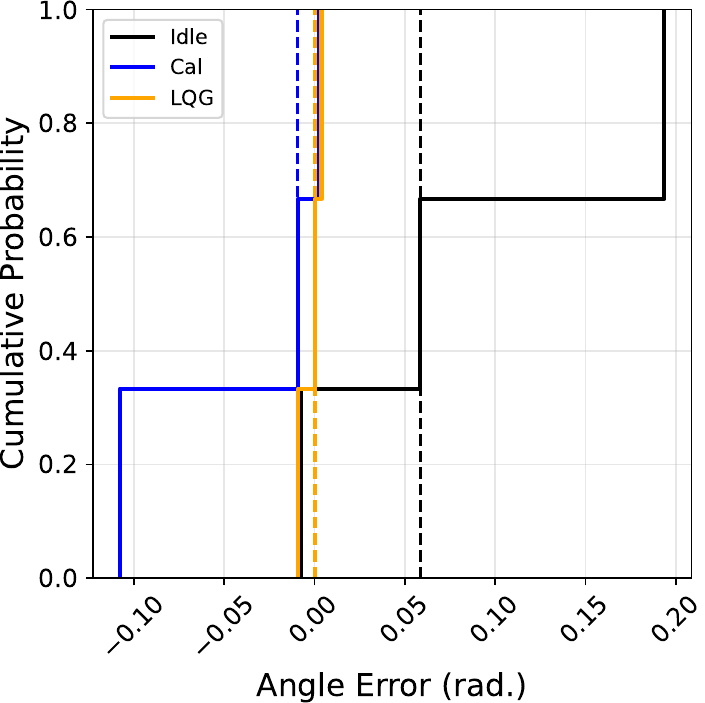}
    \caption{\textbf{CDF of $ZZ$, $IZ$, and $ZI$ Angle Errors.}
    The median angle error (for all generator phases) for the idle, recalibration, and LQG experiments is 60(70) mrad, -9(10) mrad, and 0.2(4) mrad, respectively.
    LQG regulation better stabilizes phase errors in our CZ gate than the typical calibration experiments.
    }
    \label{fig:cz_cdf}
\end{figure}

We repeat the same analysis for the $Z$ phase error in the native $X_{\pi/2}$ gates, shown in Figs.~\ref{fig:x90_z} and~\ref{fig:x90_z_cdf}.
We observe an even more profound difference in performance between the recalibrated and LQG-regulated phase errors;
namely, not only does LQG better constrain the single-qubit phases across all eight qubits on the device (as shown in Fig.~\ref{fig:x90_z_cdf}), but the dispersion for each individual qubit is much better constrained in time throughout the entire week (Fig.~\ref{fig:x90_z}).
This highlights two important facts: (1) the standard phase calibration routine for $X_{\pi/2}$ gates in superconducting qubits can lack the precision necessary for eliminating residual phase errors (see Appendix \ref{sec:x90_phase_cal}), and (2) LQG is very effective at regulating the natural fluctuation in phases, whether it be due to drift in qubit frequency and/or fluctuations in the surrounding noise environment that can result in (coherent) dephasing.

\subsection{CZ experiment}\label{subsec:cz_iterate}

In our final demonstration, we observe and compare the drift in coherent errors in a native CZ gate between a pair of qubits on our processor, with and without a control strategy, over the course of three days. 
Our sample has high levels of both microwave crosstalk and $ZZ$ crosstalk, so we do not implement simultaneous CZ gates, though control strategies for accounting for crosstalk are also an interesting avenue of exploration.
For the CZ gate, we parametrize errors based on the Hamiltonian generators of the gate: $ZZ$, $IZ$, and $ZI$. 
That is, we can measure an associated rotation angle $\vartheta_P$ for each generator $P$ using RPE adapted to a two-qubit CZ gate \cite{rudinger2025heisenberg}.
In superconducting qubits, $ZZ$ is the entangling phase of the gate, and $IZ$ and $ZI$ are local phases on the individual qubits.
Therefore, we can tune $ZZ$ using any physical parameter in the pulse (duration, amplitude, relative phase between the drives, etc.) that might modify the entanglement generated by the gate, but $IZ$ and $ZI$ are settable using virtual $Z$ gates, not physical pulses (see Appendix \ref{sec:cz_gate_cal}).

Measurements of $ZZ$, $IZ$, and $ZI$ errors in the native CZ gate are performed using CZ RPE \cite{rudinger2025heisenberg} up to a maximum depth of 256 every 30 minutes. 
We compare two control strategies: (1) recalibration of CZ amplitude and phases using standard calibration routines for this Stark-induced $ZZ$ CZ gate (see Appendix \ref{sec:cz_gate_cal}) \cite{mitchell2021hardware}, and (2) regulation via LQG using the $ZZ$, $IZ$, and $ZI$ angles measured from CZ RPE as the measured state $x_k$ at time $k$.
Both control strategies are employed every 30 minutes, prior to measuring the angle errors using RPE \footnote{
No single-qubit frequency or gate parameters are recalibrated prior to recalibrating the CZ gate.
}.
Similar to both the Ramsey and $X_{\pi/2}$ experiments, the idle, recalibration, and LQG data were taken concurrently \footnote{
Here, ``idle'' refers to the case where the CZ gate is calibrated at the beginning of the experiment and allowed to naturally drift over its duration.
}.

In Fig.~\ref{fig:cz}, we plot the idle $ZZ$, $IZ$, and $ZI$ angle errors (black), the $ZZ$, $IZ$, and $ZI$ angle errors after recalibration using parameter sweeps (blue), and the LQG-regulated $ZZ$, $IZ$, and $ZI$ angle errors (purple) over the course of three days.
We observe clear signs of drift, especially in the local phase terms in the gate.
This is likely in part due to the fact that the qubit frequencies were never recalibrated, leading to local phase corrections that drifted with the qubit frequencies.
When comparing the recalibrated (``Cal'') data with the LQG-regulated data, we observe:
\begin{enumerate}
    \item the LQG-regulated $ZZ$ entangling-phase error (and the dispersion about the mean) is an order of magnitude smaller over the three days than achieved using the recalibration procedures.
    \item LQG better constrains the $ZI$ phase over the duration of the experiment, but not by a large margin (and their respective dispersions are nearly identical).
    \item The recalibrated $IZ$ phase was consistently wrong, suggesting a systematic error in the calibration of the phase (even though the $IZ$ and $ZI$ phase experiments are identical; see Appendix \ref{sec:cz_gate_cal}). On the other hand, the LQG-regulated $IZ$ phase was more accurate (lower absolute mean value), but had worse dispersion (the angle errors fluctuated much more for $IZ$ than for $ZI$).
\end{enumerate}
When we compare a CDF of the mean angle errors of all three phases in the gate (Fig.~\ref{fig:cz_cdf}), we see a clear picture: LQG provides much more stable control across all generator phases of our CZ gate than typical recalibration procedures for the gate.

\section{Discussion and conclusion}

In this work, we introduced a framework for theoretically optimal regulation of drift in quantum processors, and we deployed a simple variant to regulate the performance of a superconducting quantum processor over long time periods in the presence of drift. The LQG technique that forms the backbone of our method is a very well established technique in classical control and is widely used across industries such as chemical engineering and robotics. The classical control overhead associated with our technique is modest, providing a technique that can potentially scale from the eight qubits demonstrated here to million-qubit, fault-tolerant machines. 

There are a number of potential future avenues for additional development on this work. In particular, we flagged that LQG control struggles to deal with jump processes, such as those associated with TLS defects in superconducting processors, and it would be useful to investigate alternatives. Further investigations can also be made into the hyperparameter tuning problem and deployment at scale. We expect that more sophisticated analysis in this area and better choice of hyperparameters would reduce the redundant estimation cycles that we deployed in our experimental demonstrations and further increase the efficiency of the protocol. One might also incorporate Bayesian techniques within the RPE estimator itself \cite{hurant2024few} for increased shot efficiency. Finally, it would be interesting to explore LQG control based on estimators other than vanilla RPE. For example, one might combine streaming GST estimation \cite{marceaux2023streaming} with this control framework to develop feedback laws that address both coherent and incoherent errors. 

Our experimental results showed substantial improvement over baseline calibration approaches, and the methods driving these results are largely platform agnostic. Given the cross-platform applicability of our techniques, the computational efficiency of the protocols, and experimental validation of the techniques, we expect that our results will be broadly applicable to many gate-based quantum processors. 

\section{Acknowledgments}
JPM, KMR, and KCY acknowledge support from the U.S. Department of
Energy, Office of Science, Office of Advanced Scientific
Computing Research Early Career Research Program. KBW acknowledges support from the U.S. Department of Energy, Office of Science, National Quantum Information Science Research Centers, Quantum Systems Accelerator. 

Sandia National Laboratories is a multi-
mission laboratory managed and operated by National Technology \& Engineering Solutions of Sandia, LLC, a wholly
owned subsidiary of Honeywell International Inc., for the
U.S. Department of Energy’s National Nuclear Security Administration under contract DE-NA0003525. This paper describes objective technical results and analysis. The views
and conclusions contained herein are those of the authors and
should not be interpreted as necessarily representing the official policies or endorsements, either expressed or implied, of
the U.S. Government. The U.S. Government is authorized to reproduce and distribute reprints for
Governmental purposes notwithstanding any copyright annotation thereon.

\clearpage

\appendix

\onecolumngrid
\section{Notation}\label{sec:notation}

Table~\ref{tab:notation} collects the symbols used in the main text and in the appendices that follow.

\begin{table}[h!]
    \centering
    \caption{Summary of notation used in the main text and appendices. Subscript $k$ denotes the regulation step, and a superscript $B$ marks quantities of the dual filter that estimates $B$ (Appendix~\ref{subsec:dual_estimation}).}
    \label{tab:notation}
    \renewcommand{\arraystretch}{1.15}
    \begin{minipage}[t]{0.49\textwidth}
    \centering
    \begin{tabular}[t]{l >{\raggedright\arraybackslash}p{0.64\linewidth}}
        \hline\hline
        Symbol & Meaning \\
        \hline
        \multicolumn{2}{l}{\textit{Device, gates, and errors}} \\
        $\theta$ & Configuration vector of all calibration parameters \\
        $\Xi$ & Map from configuration $\theta$ to error state $x$ \\
        $x$ & Error state (coherent error parameters) \\
        $\tilde{\mathcal{G}}$, $\mathcal{G}(x)$ & Target gate; noisy gate with error state $x$ \\
        $\mathcal{R}(x)$ & Residual error map $\mathcal{G}(x)\tilde{\mathcal{G}}^{-1}$ \\
        $L$ & Vector of error-generator basis elements \\
        $d$ & Hilbert-space dimension \\
        $\mathcal{F}$, $\mathcal{I}$ & Process fidelity; infidelity $\approx |x|^2$ \\
        \hline
        \multicolumn{2}{l}{\textit{Robust phase estimation}} \\
        $\phi_a$ & Eigen-phase of eigenstate $\ket{\psi_a}$ \\
        $\lambda_{ab}$ & Eigen-phase difference $\phi_b - \phi_a$ \\
        $\gamma_{ab}$ & Decay constant of the RPE signal \\
        $\zeta(l)$ & Additive SPAM/decoherence error tolerated by RPE \\
        $s_{ab}(l)$ & Complex RPE signal at depth $l$ \\
        $p^{\mathrm{I}}_{ab}$, $p^{\mathrm{Q}}_{ab}$ & In-phase and quadrature probabilities \\
        $l$, $l_{\text{max}}$ & Circuit depth; maximum consistent depth \\
        $N_{\mathrm{s}}$ & Number of shots \\
        \hline
        \multicolumn{2}{l}{\textit{Control-model estimation}} \\
        $\eta$ & Stacked innovations $x_{k+1} - x_k$ \\
        $\mathcal{U}$, $\vec{B}$ & Regression matrix; vectorized $B$ \\
        $\hat{B}$, $\Sigma$ & Dual Kalman estimate of $B$; its covariance \\
        $K^B$, $R^B$, $Q^B$ & Dual-filter gain, observation and drift covariances \\
        \hline\hline
    \end{tabular}
    \end{minipage}\hfill
    \begin{minipage}[t]{0.49\textwidth}
    \centering
    \begin{tabular}[t]{l >{\raggedright\arraybackslash}p{0.64\linewidth}}
        \hline\hline
        Symbol & Meaning \\
        \hline
        \multicolumn{2}{l}{\textit{Dynamics and Kalman filter}} \\
        $u$ & Control update to $\theta$ \\
        $A$ & Process model ($A = \mathbbm{1}$ in this work) \\
        $B$ & Control model (Jacobian of $\Xi$) \\
        $w$, $Q$ & Process (drift) noise and its covariance \\
        $y$, $H$ & Observation and observation model \\
        $v$, $R$ & Observation noise and its covariance \\
        $\hat{x}_{k|k-1}$, $\hat{x}_{k|k}$ & Prior and posterior state estimates \\
        $P$, $K$ & State-estimate covariance; Kalman gain \\
        \hline
        \multicolumn{2}{l}{\textit{LQR control}} \\
        $J$ & Quadratic cost \\
        $N$, $M$ & LQR state and control cost matrices \\
        $S$ & Solution of the DARE \\
        $G$ & LQR gain, $u = -G\hat{x}$ \\
        $\tau$ & Regulation interval \\
        $n_{\mathrm{ep}}$ & LQG updates per episode (Appendix~\ref{sec:lqg_x90}) \\
        \hline
        \multicolumn{2}{l}{\textit{Calibration routines (Appendix~\ref{sec:appendix_calibration})}} \\
        $\vartheta_P$ & Rotation angle of CZ generator $P \in \{ZZ, IZ, ZI\}$ \\
        $\delta\vartheta$ & Rotation-angle error of the $X_{\pi/2}$ gate \\
        $a$ & $X_{\pi/2}$ drive amplitude \\
        $n$ & Number of gate repetitions in amplification \\
        $\Delta$ & Artificial Ramsey detuning \\
        $\chi$ & Virtual-$Z$ compensation phase \\
        $\omega_{\mathrm{S}}$, $\vartheta_{\mathrm{S}}$ & Stark detuning; accumulated Stark phase \\
        $\kappa$ & Coupling ratio $\Omega_{12}/\Omega_{01}$ \\
        $\mathcal{C}$ & CZ conditionality \\
        $p$ & Measured or ideal outcome probability \\
        \hline\hline
    \end{tabular}
    \end{minipage}
\end{table}
\twocolumngrid

\section{Standard Calibration Routines}\label{sec:appendix_calibration}

In this section, we describe the standard calibration routines used for initial qubit and gate calibration. These routines (or some subset of them) are also used to recalibrate the qubits/gates for the ``recalibration'' control method, which is used as a baseline to which the LQG control strategy is compared. We generically call these routines ``bootstrapped parameter sweeps,'' since we are iteratively sweeping some physical parameter (drive frequency, amplitude, phase, etc.) of a control pulse, fitting the resulting sweep, and adjusting the value accordingly. ``Bootstrapping'' here refers to the fact that one sweep is usually not sufficient; instead, we iteratively refine the value using successive experiments, each of which usually contains more amplification for better fitting precision.

\subsection{Ramsey Spectroscopy}\label{sec:freq_cal}

\begin{figure*}[t]
    \centering
    \includegraphics[width=0.48\textwidth]{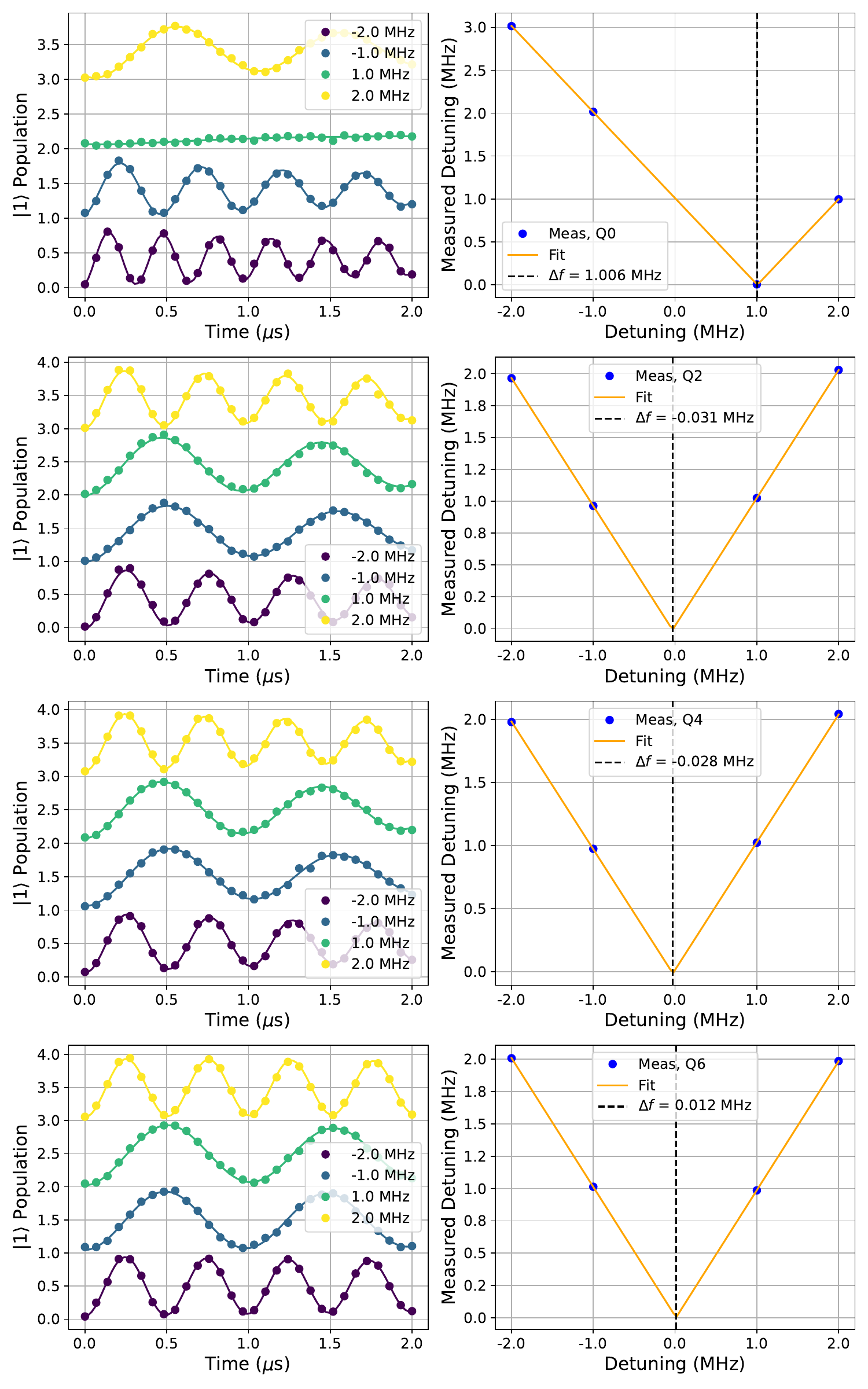}
    \hfill
    \includegraphics[width=0.48\textwidth]{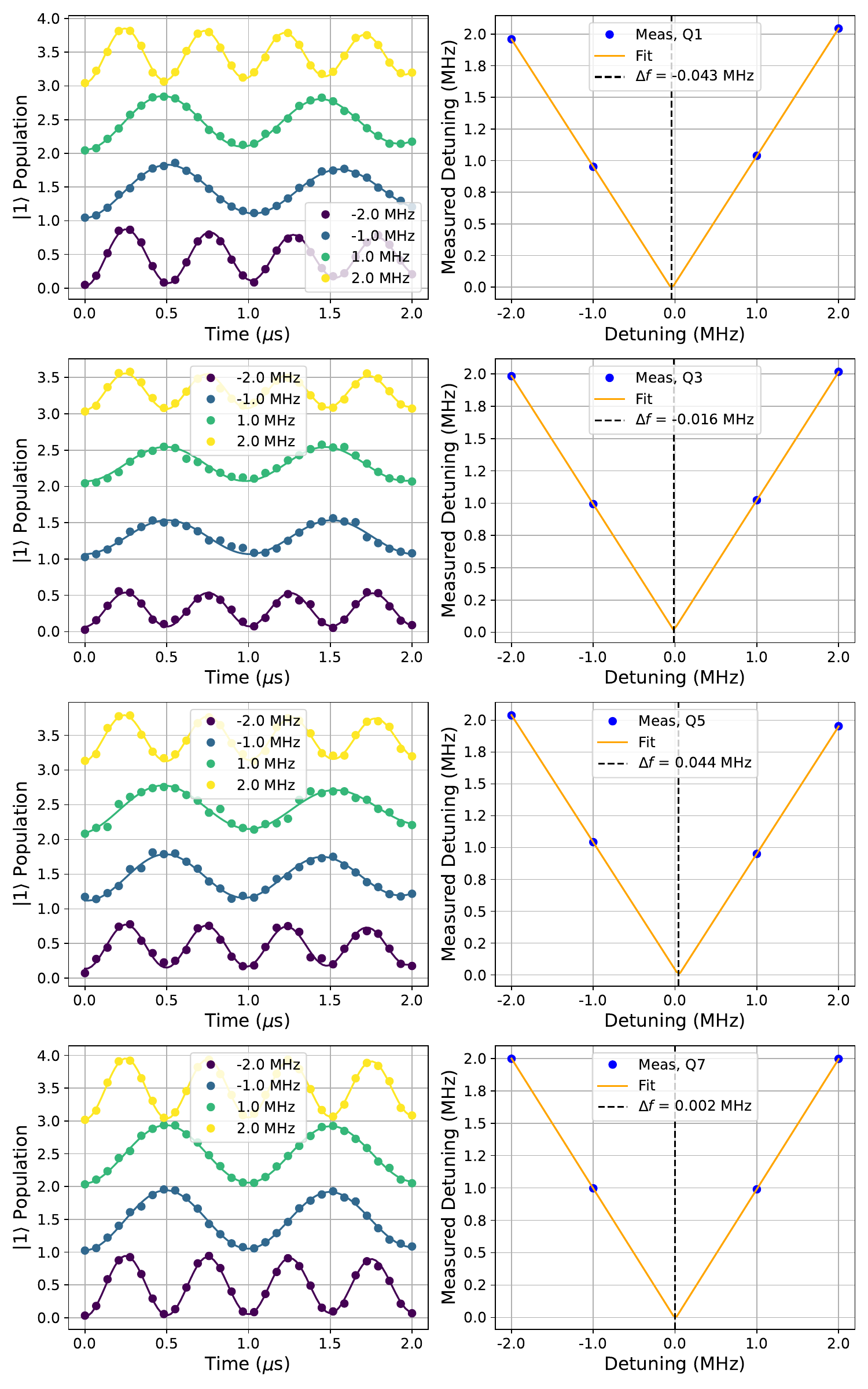}
    \caption{Ramsey Spectroscopy.
    For each qubit (Q0--Q7), the left panel shows the $\ket{1}$-state population versus idle time at four artificial detunings $\Delta/2\pi = \{-2, -1, +1, +2\}$~MHz (traces offset vertically for clarity), with solid lines showing fits to Eq.~\ref{eq:ramsey_oscillations}. 
    The right panel plots the fitted oscillation frequency against $\Delta$; the vertex of the absolute-value fit (dashed line) gives the residual detuning $\delta f$ between the qubit and its drive.
    Q0 shows a $\sim 1$~MHz drive miscalibration, evident from the flat trace around $\Delta = +1$~MHz.}
    \label{fig:ramsey_spectroscopy}
\end{figure*}

We calibrate qubit frequencies using Ramsey spectroscopy \cite{ramsey1950molecular}, a standard technique for measuring the detuning between a qubit's transition frequency $\omega_q$ and the frequency $\omega_d$ of the drive used to address it.
The qubit is prepared in a superposition state with an $X_{\pi/2}$ (or $Y_{\pi/2}$) pulse, allowed to evolve freely for a variable idle time $t$, mapped back to the computational basis with a second identical pulse, and measured.
In the rotating frame of the drive, a finite detuning causes the Bloch vector to precess along the equator between $\ket{+i}$ and $\ket{-i}$; the final pulse converts the accumulated phase into a population difference, so that the $\ket{1}$-state population $p_{\ket{1}}$ oscillates sinusoidally in $t$.
Throughout, $\omega$ denotes an angular frequency while numerical values are quoted as ordinary frequencies, e.g., $\Delta/2\pi = 2$~MHz.

During the idle time the qubit is also subject to stochastic longitudinal noise, which causes the qubit frequency to fluctuate and the Bloch vector to precess both forwards and backwards in the rotating frame. 
This \emph{pure dephasing} depolarizes the transverse component of the Bloch vector and damps the oscillations exponentially, so Ramsey data are fit to
\begin{equation}\label{eq:ramsey_oscillations}
    p_{\ket{1}}(t) = \tfrac{1}{2}\left[1 + e^{-\Gamma_2 t} \cos(\hat{\omega} t)\right]~,
\end{equation}
where $\Gamma_2$ is the dephasing rate and $\hat{\omega}$ the fitted oscillation frequency.
Since the cosine is even in its argument, the fit is insensitive to the sign of the detuning and returns the magnitude $\hat{\omega} \simeq |\delta\omega|$.

\begin{table}[t!]
    \centering
    \begin{tabular}{lcccccccc}
        \hline
        \hline
        Qubit & Q0 & Q1 & Q2 & Q3 & Q4 & Q5 & Q6 & Q7 \\
        \hline
        $\delta f$ (MHz) & 1.01 & $-0.04$ & $-0.03$ & 0.02 & 0.03 & 0.04 & 0.01 & 0.00 \\
        \hline
    \end{tabular}
    \caption{Natural detuning $\delta f = (\omega_q - \omega_d)/2\pi$ of each
    qubit from its drive, read off from the vertex of the absolute-value fits in
    Fig.~\ref{fig:ramsey_spectroscopy}. A positive value indicates a qubit above
    its drive; calibration proceeds by updating $f_d \rightarrow f_d + \delta f$.}
    \label{tab:ramsey_detunings}
\end{table}

Oscillations are only visible for $t \lesssim \Gamma_2^{-1}$, so a small natural detuning $\delta\omega_0 \equiv \omega_q - \omega_d$ may not complete enough periods to be fit reliably.
It is therefore common to drive at an intentionally large total detuning, $\delta\omega = \delta\omega_0 - \Delta$, where $\Delta$ is an \emph{artificial} detuning applied to the drive.
In practice, $\Delta$ is implemented as a virtual $Z$ rotation of phase $\Delta t$ inserted after the idle, so no additional physical
pulse is required.
Repeating the experiment for several values of $\Delta$ bracketing the expected qubit frequency and plotting $\hat{\omega}$ against $\Delta$ yields a V-shaped curve of slope $\pm 1$ whose vertex sits at $\Delta = \delta\omega_0$, giving the natural detuning directly.

Figure~\ref{fig:ramsey_spectroscopy} shows this procedure applied to all eight qubits on our QPU.
Each qubit was measured at four artificial detunings, $\Delta/2\pi = \{-2,-1,+1,+2\}$~MHz, over idle times spanning $0$--$2~\mu$s.
The resulting oscillations (left panels, offset vertically for clarity) show near-unity contrast with only a weak exponential envelope over this window, indicating $\Gamma_2^{-1} \gg 2~\mu$s for every qubit.
Fitting each trace to Eq.~\ref{eq:ramsey_oscillations} and plotting $\hat{\omega}$ against $\Delta$ (right panels) yields the expected absolute-value curves, whose vertices give the frequency corrections listed in Table~\ref{tab:ramsey_detunings}.

As we can see, seven of the eight qubits are detuned by less than $50$~kHz from their respective drives.
Q0 is a clear outlier, with a vertex at $\Delta/2\pi \approx 1.01$~MHz, placing its transition almost exactly $1$~MHz above its drive.
This is directly visible in the raw data: the $\Delta/2\pi = +1$~MHz trace is nearly flat, since the artificial detuning cancels the natural detuning and the Bloch vector does not precess, while the $\Delta/2\pi = -2$~MHz trace oscillates at $\sim 3$~MHz.
The corresponding V-curve is therefore asymmetric about $\Delta = 0$, with its vertex displaced by the frequency correction required to bring the drive back onto resonance.

The absolute-value fit is needed because Eq.~\ref{eq:ramsey_oscillations} discards the sign of $\delta\omega$. That sign can instead be recovered from a single artificial detuning by also measuring the oscillations in an orthogonal basis with a final $Y_{\pi/2}$ gate, which projects the quadrature component and yields a signal $\propto \sin(\delta\omega\,t)$. Writing the two normalized traces as the \emph{in-phase} $\mathrm{I}(t) = 2p^{XX}_{\ket{1}}(t) - 1$ and \emph{quadrature} $\mathrm{Q}(t) = 2p^{XY}_{\ket{1}}(t) - 1$ signals, they combine into a single complex
trajectory
\begin{equation}\label{eq:ramsey_complex}
    s(t) = \mathrm{I}(t) + i\,\mathrm{Q}(t) = e^{-\Gamma_2 t}\, e^{i \delta\omega t}~,
\end{equation}
whose unwrapped phase winds linearly at a rate giving $\delta\omega$ with its sign, using two experiments rather than four.
No new gate is required: the quadrature measurement is obtained by advancing the phase of the second $\pi/2$ pulse by $\pi/2$.

The multi-detuning sweep is nevertheless preferred for careful calibration, principally because it is more robust to fit failures.
All of the points must lie on a V of known slope $\pm 1$, so the fit can still succeed even when one of the underlying Ramsey traces does not.
Q0 in Fig.~\ref{fig:ramsey_spectroscopy} illustrates this: its trace at $\Delta/2\pi = +1$~MHz is nearly flat, and a single-detuning measurement taken near that setting would have returned no usable fit, whereas the sweep still locates the vertex from the remaining points.
The sweep also covers a wider range of detunings, which matters whenever the qubit frequency is not already known to within a fraction of $\Delta$.
In general, the more points selected for the sweep, the more robust it is to fit failures and the better constrained the vertex; in practice we find four points sufficient, as this tolerates any single fit failure while remaining fast to measure (it takes only twice as long as the quadrature experiment).

The quadrature method is therefore better suited to rapid recalibration of a qubit already near resonance, and the sweep to more robust (re)calibration after longer periods.
Since a qubit can drift significantly between successive recalibrations, and our goal is to recalibrate qubit frequencies without human intervention over the course of an entire week, we prefer the sweep method.

\subsection{Single-qubit Gate Calibration}\label{sec:x90_cal}

\subsubsection{Amplitude Calibration}\label{sec:x90_amp_cal}

\begin{figure*}[t]
    \centering
    \includegraphics[width=0.96\textwidth]{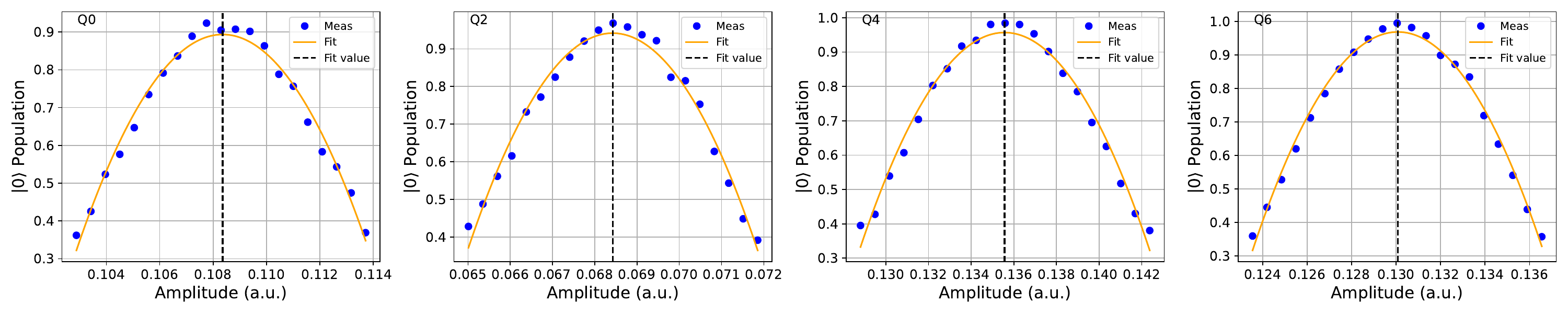}
    \vfill
    \includegraphics[width=0.96\textwidth]{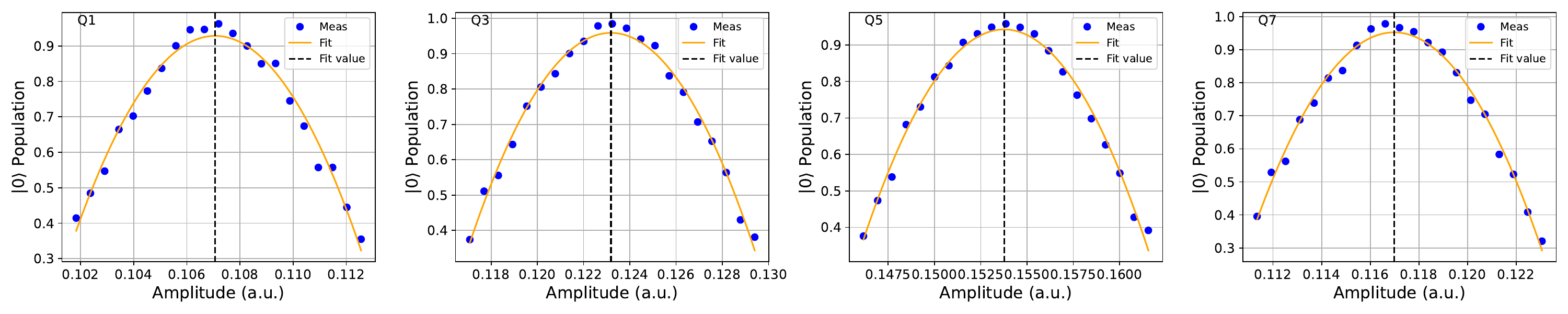}
    \caption{
    Single-qubit Amplitude Calibration. 
    For each qubit (Q0--Q7), the measured $\ket{0}$-state population (blue points) is plotted against the amplitude of the $X_{\pi/2}$ pulse envelope, in the arbitrary units of the control hardware, for an intermediate iteration of the bootstrapped calibration described in the text ($n = 48$ repetitions of the gate, 256 shots per point).
    The qubit is prepared in $\ket{0}$ and the sequence $X_{\pi/2}^{n}$ is applied with $n$ an integer multiple of four, so that a correctly calibrated gate returns the qubit to $\ket{0}$, while a residual rotation-angle error produces the quadratic response of Eq.~\ref{eq:amp_cal_parabola}. 
    Orange curves are least-squares parabolic fits and the dashed vertical lines mark the fitted vertices, which are adopted as the calibrated amplitudes at the current iteration.
    The sweep window spans $\pm 15\%$ for $n=4$ to $\pm 0.1\%$ at $n=256$ about the estimate from the previous iteration, chosen to remain within the quadratic region of the response.
    Optimal amplitudes differ between qubits, reflecting qubit-to-qubit variation in drive-line attenuation and drive coupling.
    Peak populations fall below unity by $2$--$7\%$, consistent with readout assignment error together with relaxation over the $n t_g$ duration of the sequence.
    }
    \label{fig:amplitude_calibration}
\end{figure*} 

The rotation angle of the single-qubit $X_{\pi/2}$ gate is set by the amplitude of the pulse envelope, which we calibrate through a bootstrapped sequence of amplitude sweeps with increasing sensitivity.
A coarse estimate is obtained by playing a single $X_{\pi/2}$ gate and measuring the $\ket{0}$-state population over a wide range of amplitudes (e.g., $[0,1]$ in the arbitrary units used by the control hardware, which map linearly onto the output voltage range of the arbitrary waveform generator).
Fitting the resulting Rabi oscillation to a sinusoid and taking the quarter-period point, where $p_{\ket{0}} \approx 0.5$, yields an initial estimate $a_0$.

The amplitude is then refined iteratively by error amplification \cite{Chow2009}, sometimes called the ``bang-bang'' protocol \cite{Hyypp2024}: starting from $\ket{0}$, we play $X_{\pi/2}^{n}$ with $n$ an integer multiple of four, sweeping the amplitude over a narrow window centered on the current amplitude estimate $a$ (e.g., $[0.99a, 1.01a]$).
Because $X_{\pi/2}^{n} = \mathbbm{1}$ up to a global phase whenever $n$ is a multiple of four, a perfectly calibrated gate returns the qubit to $\ket{0}$ for every $n$ in the sequence.
A residual rotation-angle error $\delta\vartheta$, i.e., an actual rotation of $\pi/2 + \delta\vartheta$ per gate, instead accumulates coherently over the sequence and yields
\begin{equation}
    p_{\ket{0}}(n) = \cos^{2}\!\left(\frac{n\,\delta\vartheta}{2}\right)
    \simeq 1 - \frac{(n\,\delta\vartheta)^{2}}{4} ~,
    \label{eq:amp_cal_parabola}
\end{equation}
so that the measured population is quadratic in the angle error with a curvature that grows as $n^{2}$.
Near the optimum, the angle error is linear in the amplitude detuning, and a new estimate of $a$ is therefore obtained by fitting the measured populations to a parabola and extracting the vertex of the fit.
Since the half-width of the quadratic region scales as $1/n$, the sweep window must be narrowed in proportion at each iteration; equivalently, the fractional precision on $a$ improves as $1/n$ until it saturates.

The procedure terminates when decoherence and noise degrade the measured populations to the point that a parabolic fit is no longer well conditioned.
Two effects set this limit in practice: the contrast of Eq.~\ref{eq:amp_cal_parabola} is suppressed over the total sequence duration $n t_g$ (where $t_g = 30$ ns is the single-qubit gate time) due to relaxation, dephasing, and readout errors, and any population that leaks out of the computational subspace accumulates over the same sequence, introducing a systematic offset from $p_{\ket{0}} = 1$ that is not captured by the fit model.
In our system, this places the useful range at $n \lesssim 256$ when calibrated in parallel.
As shown in Fig.~\ref{fig:amplitude_calibration}, an intermediate iteration at $n=48$ produces a well-resolved parabolic response for all eight qubits, even when measured in parallel, from which the calibrated amplitude is extracted.

\subsubsection{Phase Calibration}\label{sec:x90_phase_cal}

\begin{figure*}[t]
    \centering
    \includegraphics[width=0.96\textwidth]{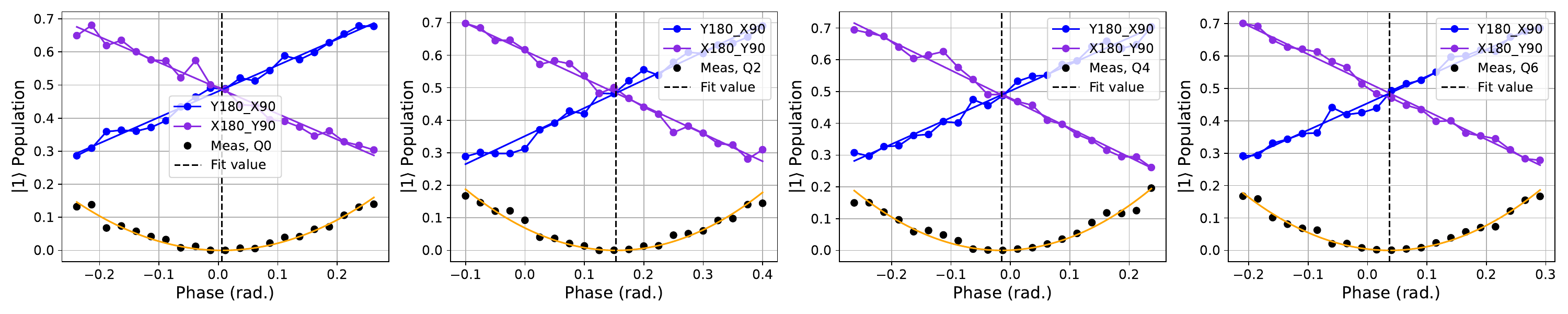}
    \vfill
    \includegraphics[width=0.96\textwidth]{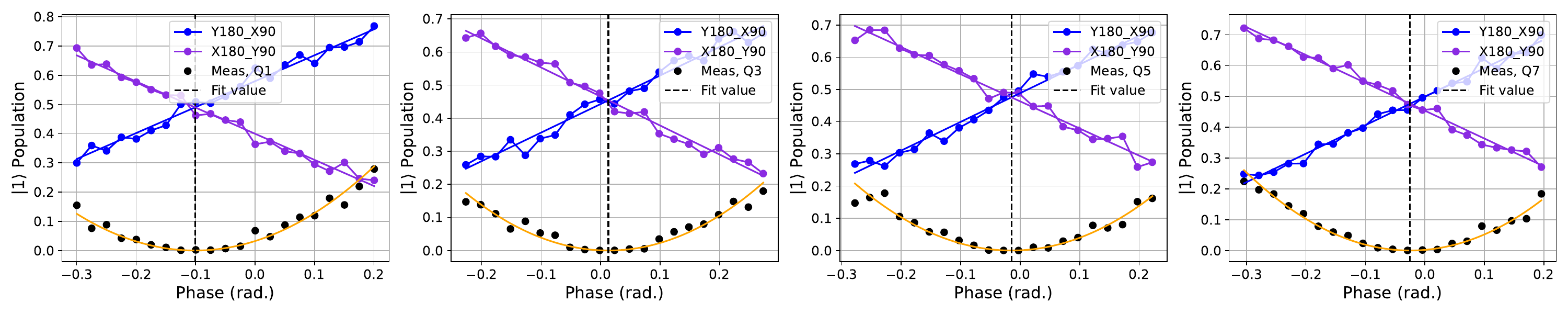}
    \caption{%
        Single-qubit Phase Calibration.
        For each qubit (Q0--Q7) we sweep the virtual phase $\chi$ of the compensated gate $Z_\chi\,X_{\pi/2}\,Z_\chi$ of Eq.~\ref{eq:calibrated_gate} and measure the $\ket{1}$ population following two AllXY sequences with equal and opposite first-order sensitivity to the residual Stark-induced phase: a $Y_\pi$ gate followed by an $X_{\pi/2}$ gate (\texttt{Y180\_X90}, blue) and an $X_\pi$ gate followed by a $Y_{\pi/2}$ gate (\texttt{X180\_Y90}, purple).
        Both sequences ideally prepare an equal superposition, $p(\ket{1}) = 1/2$, so the two branches cross where the residual phase vanishes.
        Black points show the squared difference of the two branches, $(p_{\texttt{Y180\_X90}} - p_{\texttt{X180\_Y90}})^2$, which is quadratic in the residual phase $\delta\chi = \chi - \chi^\star$ by Eq.~\ref{eq:linear_response}.
        The orange curve is a parabolic fit to these points, and the dashed vertical line marks its vertex $\chi^\star$, which is the calibrated phase subsequently applied to the native $X_{\pi/2}$ gate.
        The sweep window is centered on each qubit's previously calibrated value, so the horizontal range differs from panel to panel.
    }
    \label{fig:phase_calibration}
\end{figure*} 

The microwave drive used to implement the native $X_{\pi/2}$ gate does not only couple the $\ket{0}\leftrightarrow\ket{1}$ transition.
Because the transmon is only weakly anharmonic, the drive intended for the $\ket{0}\leftrightarrow\ket{1}$ transition is detuned from the $\ket{1}\leftrightarrow\ket{2}$ transition by only the anharmonicity $\alpha$.
The resulting off-resonant coupling repels the $\ket{1}$ level, ac-Stark shifting the $\ket{0}\leftrightarrow\ket{1}$ transition frequency for the duration of the pulse \cite{Motzoi2009, gambetta2011analytic, Chen2016}.
To leading order this appears as a time-dependent detuning between the drive and the qubit,
\begin{equation}
    \omega_{\mathrm{S}}(t) = \frac{\mathcal{E}_x(t)^2}{4\alpha}\left(\kappa^2 - 4\beta\alpha\right),
    \label{eq:stark_detuning}
\end{equation}
where $\mathcal{E}_x(t)$ is the in-phase drive envelope, $\alpha = \omega_{12} - \omega_{01}$ is the anharmonicity, $\kappa = \Omega_{12}/\Omega_{01}$ is the relative coupling strength of the two transitions, and $\beta$ is the DRAG scale parameter \cite{Motzoi2009, Chow2010}.
Integrated over the duration of the gate, Eq.~\ref{eq:stark_detuning} accumulates a spurious rotation $\vartheta_{\mathrm{S}} = \int_0^{t_g}\omega_{\mathrm{S}}(t)\,dt$ about the $Z$ axis.
Note that $\omega_{\mathrm{S}}(t)$ is quadratic in the drive amplitude, so the phase error grows as the gate is made shorter and stronger, precisely the regime in which we would like to operate.

The consequence is that the physical pulse implements a rotation that is dressed by this phase on both sides,
\begin{equation}
    \tilde{X}_{\pi/2} \simeq Z_{\vartheta_{\mathrm{S}}/2}\, X_{\pi/2}\, Z_{\vartheta_{\mathrm{S}}/2},
    \label{eq:dressed_gate}
\end{equation}
where the phase is split symmetrically because $\omega_{\mathrm{S}}(t) \propto \mathcal{E}_x(t)^2$ is symmetric in time about the center of a symmetric envelope.
Operationally, an $X_{\pi/2}$ gate applied to a qubit in $\ket{0}$ therefore does not prepare $\ket{-i}$, but rather a state displaced from $\ket{-i}$ along the equator by a small phase.

To account for this phase error in calibration, we can employ one of two strategies:
\begin{enumerate}
    \item use Derivative Removal by Adiabatic Gate (DRAG) \cite{Motzoi2009, gambetta2011analytic, Hyypp2024} to null the phase error directly, by choosing $\beta = \kappa^2/4\alpha$ so that $\omega_{\mathrm{S}}(t)$ in Eq.~\ref{eq:stark_detuning} vanishes, or
    \item use virtual $Z$ gates \cite{McKay2017} to compensate for the accumulated phase in software.
\end{enumerate}
Because the DRAG parameter can also be used to suppress leakage out of the computational subspace \cite{Motzoi2009, Chen2016, Hyypp2024}, and because the value of $\beta$ that minimizes leakage is in general \emph{not} the value that nulls the phase error --- the two optima are observed to differ by roughly a factor of two \cite{Chen2016} --- a single DRAG parameter cannot satisfy both objectives simultaneously.
We therefore prefer method (2), which leaves $\beta$ as a free parameter dedicated to leakage optimization.
Virtual $Z$ gates are an attractive choice here because they are implemented as frame updates on the control electronics, and are therefore exact and consume no additional gate time \cite{McKay2017}.

To compensate the phase error in our native $X_{\pi/2}$ gate, we sandwich the physical pulse between two virtual phase gates $Z_\chi$ parametrized by a common phase $\chi$,
\begin{equation}
    X_{\pi/2}^\mathrm{cal} = Z_\chi\, \tilde{X}_{\pi/2}\, Z_\chi,
    \label{eq:calibrated_gate}
\end{equation}
and calibrate $\chi$ to cancel the Stark-induced phase shift.
Comparing Eq.~\ref{eq:calibrated_gate} with Eq.~\ref{eq:dressed_gate}, the calibrated gate reduces to the ideal $X_{\pi/2}$ when $\chi = -\vartheta_{\mathrm{S}}/2$.
The symmetric placement is what makes the compensated gate correct as a unitary, rather than merely correct up to a fixed change of frame.
This can be seen by considering the two extreme cases.
If the qubit begins in an eigenstate of $Z$, the leading $Z_\chi$ acts as a global phase and only the trailing $Z_\chi$ can undo the error.
Conversely, if the gate \emph{ends} on an eigenstate of $Z$ --- as it does for an input state of $\ket{\pm i}$ --- the trailing $Z_\chi$ acts as a global phase and only the leading $Z_\chi$ can undo the error.
Applying the full phase on a single side would leave the gate equal to a $\pi/2$ rotation about a tilted equatorial axis, which is harmless only for the restricted class of experiments that begin and end in the computational basis.

To calibrate $\chi$, we take two AllXY sequences \cite{Chow2010, reed2013entanglement} with opposite sign of error --- a $Y_\pi$ gate followed by an $X_{\pi/2}$ gate (\texttt{Y180\_X90}), and an $X_\pi$ gate followed by a $Y_{\pi/2}$ gate (\texttt{X180\_Y90}), where $X_\pi$, $Y_\pi$, and $Y_{\pi/2}$ gates are compiled in terms of the native $X_{\pi/2}$ gate and virtual $Z$ gates --- and sweep the virtual phase, as shown in Fig.~\ref{fig:phase_calibration}.
Both sequences ideally leave the qubit in an equal superposition, so that $p(\ket{1}) = 1/2$ independent of $\chi$.
In the presence of a residual phase $\delta\chi = \chi - \chi^\star$, however, the two sequences respond linearly and with opposite slope,
\begin{equation}
    p_{\texttt{Y180\_X90}}(\ket{1}) \simeq \tfrac{1}{2} - \delta\chi,
    \qquad
    p_{\texttt{X180\_Y90}}(\ket{1}) \simeq \tfrac{1}{2} + \delta\chi,
    \label{eq:linear_response}
\end{equation}
so that the two curves cross at the calibrated phase $\chi^\star$.
We can either perform a linear fit on both sequences separately and find where they intersect, or fit the squared difference of the two traces, $\left(p_{\texttt{Y180\_X90}} - p_{\texttt{X180\_Y90}}\right)^2 \simeq 4(\delta\chi)^2$, to a parabola and take its vertex as the calibrated value.

\subsection{CZ Gate Calibration}\label{sec:cz_gate_cal}

\begin{figure*}[t]
    \centering
    \includegraphics[width=0.47\textwidth]{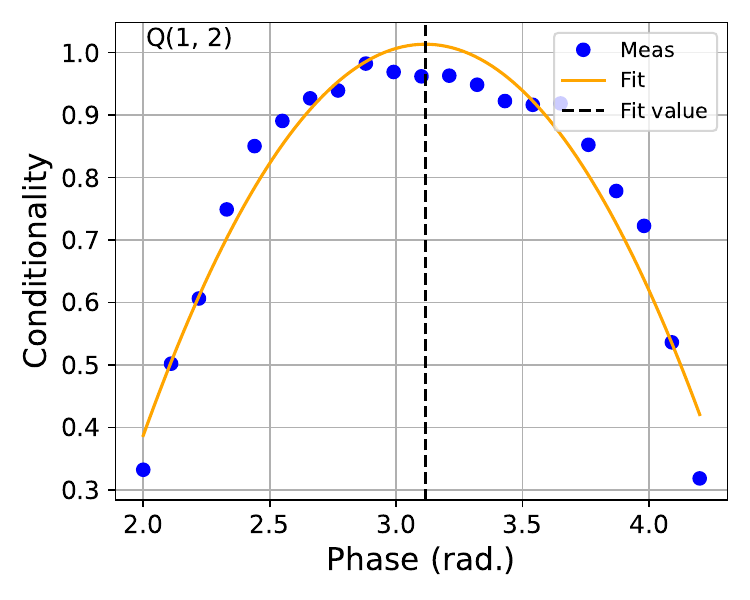}
    \includegraphics[width=0.47\textwidth]{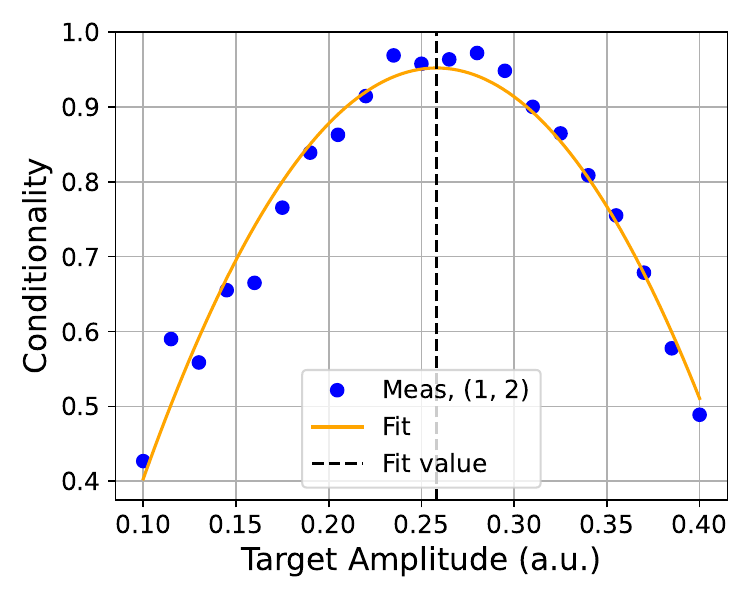}
    \vfill
    \includegraphics[width=0.96\textwidth]{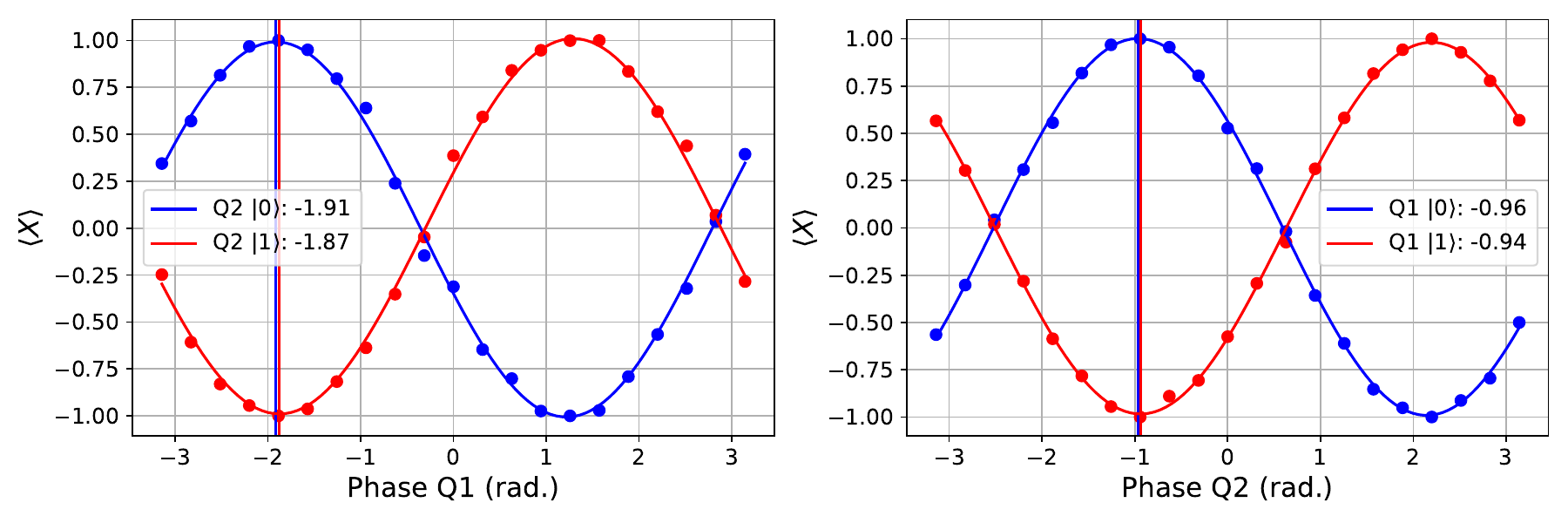}
    \caption{
    Calibration of the siZZle CZ gate on the qubit pair $(Q_1, Q_2)$.
    \textbf{Top row:} conditionality $\mathcal{C}$ measured as a function of the relative phase between the two simultaneous drives (left) and of the drive amplitude (right), where the two amplitudes are locked to a fixed ratio so that a single common drive strength is swept.
    In both cases the measured values (blue) are fit to a parabola about the extremum (orange), and the location of the fit maximum (dashed black) is taken as the calibrated parameter.
    The phase sweep peaks near $\pi$ and the amplitude sweep near $0.26$~a.u., both reaching $\mathcal{C} \approx 1$, indicating a maximally entangling gate.
    \textbf{Bottom row:} calibration of the local $IZ$ and $ZI$ phases.
    The virtual phase applied to $Q_1$ (left) or $Q_2$ (right) after the CZ pulse is swept while the partner qubit is prepared in $\ket{0}$ (blue) or $\ket{1}$ (red), and $\langle X \rangle$ is measured on the swept qubit.
    Both oscillations are fit to a cosine, and the average of the two extracted extrema (vertical lines, with the fitted values given in the legend) gives the frame update that simultaneously sets $\langle X \rangle = +1$ for the partner in $\ket{0}$ and $\langle X \rangle = -1$ for the partner in $\ket{1}$.
    That the blue and red vertical lines nearly coincide in each panel confirms that the conditional phase is already close to $\pi$, so that a single frame update per qubit suffices.
    }
    \label{fig:cz_calibration}
\end{figure*} 

Our two-qubit CZ gate is implemented using the ``siZZle'' protocol between two fixed-frequency transmons with a fixed capacitive coupling \cite{mitchell2021hardware, wei2022hamiltonian}.
To realize the gate, both qubits are driven simultaneously and off-resonantly at a \emph{common} frequency $\omega_d$ that sits in the ``straddling regime'' between the $\ket{0} \rightarrow \ket{1}$ and $\ket{1} \rightarrow \ket{2}$ transitions of the two qubits, which causes a state-dependent Stark shift and induces a strong dynamic $ZZ$ interaction.

The gate has a handful of free parameters, all of them properties of the two drive pulses.
The common drive frequency sets the detuning from each qubit and carries the most freedom, since it is constrained only by the need to stay clear of other spurious transitions rather than being pinned to a resonance condition, as in the cross-resonance gate.
The two drive amplitudes set the strength of the induced interaction, which vanishes if either tone is turned off; in practice they are locked to a fixed ratio, so that a single common drive strength is swept rather than an independent pair.
The relative phase between the two tones is physical, and it controls both the magnitude and the sign of the induced $ZZ$, allowing the drive-induced interaction to either reinforce or cancel the static coupling.
The pulse duration and envelope then fix the total conditional phase accumulated over the gate, which is the time integral of the instantaneous $ZZ$ rate.
In practice, the duration of the gate is usually fixed (e.g., $t_g = 400$~ns in our case), and the amplitude is calibrated to set the conditional phase to $\pi$.
Two virtual-$Z$ gates following the CZ pulse, one per qubit, absorb the single-qubit phases accumulated during the drive; these control the local $IZ$ and $ZI$ phases, and are implemented as frame updates rather than physical pulse parameters.

Every parameter sweep of the CZ pulse is scored against a single scalar, the \emph{conditionality}: the separation between the target-qubit Bloch vectors conditioned on the two control states.
This requires implementing partial tomography on the target qubit when the control is in $\{\ket{0}, \ket{1}\}$\footnote{
Note that the CZ gate is symmetric in which qubit is ``control'' and which qubit is ``target.''
In practice, for a CZ gate implemented on qubits ($Q_c$, $Q_t$), the first qubit label $Q_c$ is referred to as the control qubit, and the second qubit label $Q_t$ is referred to as the target qubit.
}.
To measure the conditionality, we:
\begin{enumerate}
    \item Prepare the target in $\ket{+}$ and the control in $\ket{c}$ with $c\in\{0,1\}$.
    \item Apply the CZ pulse, then tomograph the target qubit in both $X$ and $Y$.
    \item Construct the equatorial Bloch vector of the target for each control state:
        \begin{equation}
            \vec{r}_c = \big(\langle X \rangle_c,\, \langle Y \rangle_c\big) ~.
        \end{equation}
    \item The conditionality is half the separation between the two conditional Bloch vectors:
        \begin{equation}\label{eq:conditionality}
            \mathcal{C} \equiv \tfrac{1}{2} \lVert \vec{r}_0 - \vec{r}_1 \rVert ~,
        \end{equation}
        which reaches $\mathcal{C} = 1$ when the two vectors are antipodal and of unit length.
\end{enumerate}
Thus, to produce a maximally-entangling CZ gate, we want to maximize the conditionality $\mathcal{C}$.
Because a virtual-$Z$ on either qubit rotates both conditional Bloch vectors identically, $\mathcal{C}$ is invariant under the local $IZ$ and $ZI$ phases; this is what allows the local phases to be left uncalibrated until the end, including during the amplification sequences described below.

To calibrate the CZ gate, we perform the following parameter sweeps of the simultaneous drive pulses (see Fig.~\ref{fig:cz_calibration}), for a given drive frequency:
\begin{enumerate}
    \item Relative phase: we sweep the relative phase between the drive pulses and measure the conditionality at each phase.
    We fit the resulting conditionality values to a parabola about the extremum and take the location of the maximum, which ideally reaches $\mathcal{C} = 1$.
    \item Pulse amplitude: we sweep the amplitude of the target drive, with the control drive locked to it at the fixed ratio, and measure the conditionality at each amplitude.
    We again fit to a parabola and take the location of the maximum.
\end{enumerate}
Because the induced $ZZ$ rate depends on the product of the two drive amplitudes and on the cosine of their relative phase, these two sweeps are coupled, and we can iterate between them until both converge, if needed.
Note that $\mathcal{C}$ is maximized when the accumulated conditional phase equals $\pi$, rather than when the induced $ZZ$ rate is largest.
These coincide provided the drive is not strong enough to overshoot $\pi$; if it is, $\mathcal{C}$ saturates on either side of the optimum and the sweep develops a double-peaked structure for which the parabolic fit is invalid.

In theory, the drive frequency that we choose might not be optimal, but as shown in Ref.~\cite{mitchell2021hardware}, this gate can operate at a wide range of drive frequencies and amplitudes, so picking a drive frequency in the straddling regime ahead of time based on the measured transition frequencies of each individual qubit is usually sufficient, without needing to resort to the costly 2D sweeps shown in Ref.~\cite{mitchell2021hardware}.

Much like the pulse amplification used to fine-tune the amplitude in a single-qubit $X_{\pi/2}$ pulse, we can use pulse amplification to fine-tune the amplitudes of the drives in the siZZle gate by applying $n$ CZ gates back-to-back before measuring the conditionality, where $n$ is now an odd integer (because an odd number of CZs is logically equivalent to a single CZ gate), and narrowing the range of our amplitude sweeps each time.

Finally, we fix the local phases of the two qubits in the CZ --- the $IZ$ and $ZI$ phases --- through a simple phase sweep shown in Fig.~\ref{fig:cz_calibration}.
For example, to fix $IZ$, we:
\begin{enumerate}
    \item Prepare the target in $\ket{+}$ and the control in $\ket{c}$ with $c\in\{0,1\}$.
    \item Apply the CZ pulse.
    \item Sweep the virtual phase applied to the target qubit after the CZ pulse.
    \item Measure $\langle X \rangle$ on the target qubit for each phase.
    \item Fit both oscillations to a cosine and find the (average) phase value that sets $\langle X \rangle = 1$ when the control qubit is in $\ket{0}$, and $\langle X \rangle = -1$ when the control qubit is in $\ket{1}$.
\end{enumerate}
To fix $ZI$, we simply repeat the experiment with the roles of the control/target qubits reversed.

\begin{figure*}[t!]
    \centering
    \includegraphics[width=1.0\textwidth]{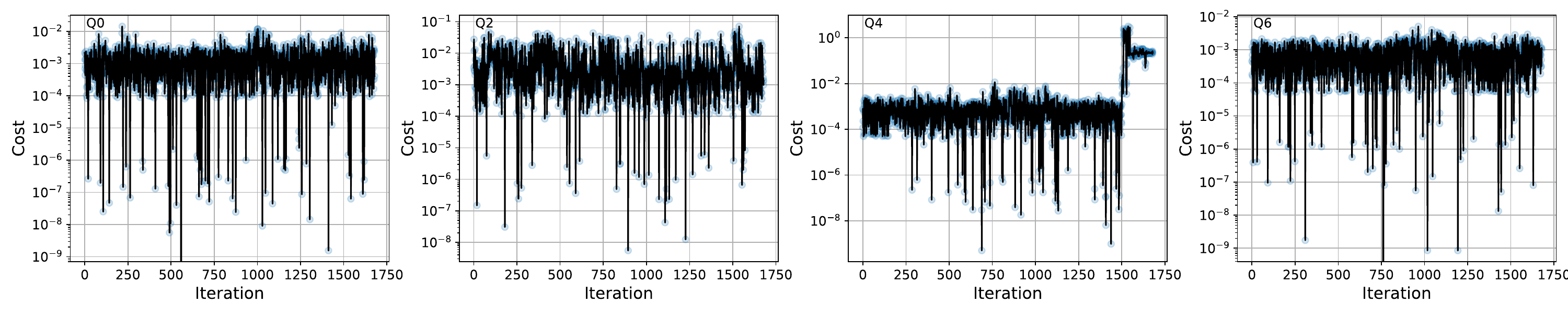}
    \vfill
    \includegraphics[width=1.0\textwidth]{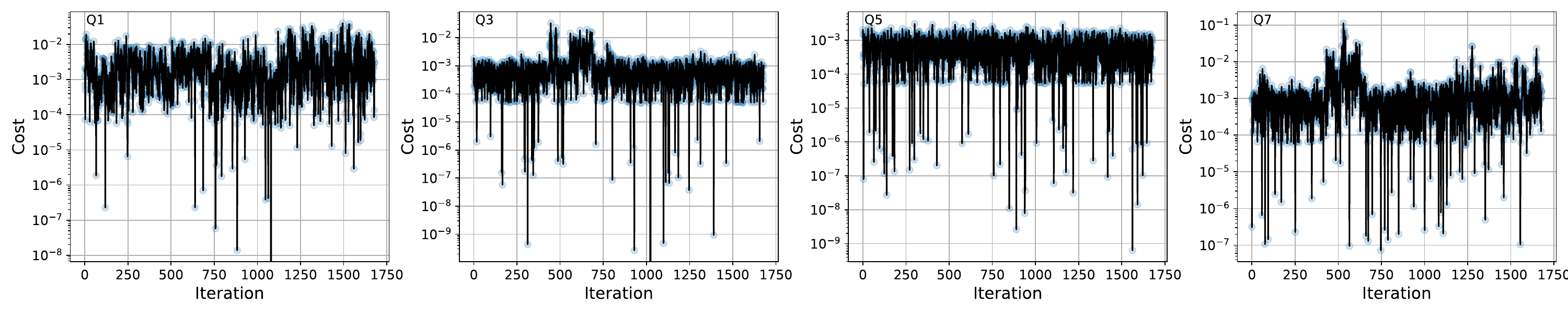}
    \caption{%
    Per-qubit $X_{\pi/2}$ rotation-angle error under closed-loop LQG control over one week of continuous QPU operation.
    Each panel plots the residual $|\delta\vartheta_k|$ for one qubit, where $\delta\vartheta_k$ is the deviation of the achieved $X_{\pi/2}$ rotation angle from $\pi/2$ as estimated by RPE at update $k$.
    The controller wakes every $30$~min and executes $n_{\mathrm{ep}} = 5$ finite-horizon LQG updates, after which the drive amplitude that produced the lowest cost within that episode is retained until the next episode, while the Kalman state estimate and its covariance persist across episodes for the full week, so that the loop realizes an effectively infinite-horizon regulator on the slow timescale.
    The x-axis accordingly spans $5 \times 48 \times 7 = 1680$ updates at $240$ measurements per day.
    Note that the vertical ranges differ between panels; typical residuals sit between $10^{-4}$ and $10^{-3}$~rad, with Q5 holding the tightest distribution and Q2 and Q7 the broadest.
    Downward excursions below $\sim 10^{-6}$~rad are zero crossings of the residual within the RPE noise floor rather than genuine improvements in calibration accuracy, so the upper envelope and the geometric mean of each trace, not the minima, are the meaningful figures of merit.
    Q4 loses lock near update $1500$ (day $6.3$), where the residual rises by more than three orders of magnitude to $\sim 0.3$~rad and remains there for the balance of the run, consistent with the suspected TLS event explained in the main text.
    }
    \label{fig:opt_convergence}
\end{figure*} 

\subsection{Closed-loop Stabilization of the $X_{\pi/2}$ Rotation Angle}\label{sec:lqg_x90}

The LQG control strategy employed in this work was designed based on heuristic performance, rather than the theoretical optimal design.
In this section, we outline how LQG was deployed to regulate the over/under-rotation errors in single-qubit $X_{\pi/2}$ gates.
A similar strategy was deployed for the other control tasks (single-qubit frequency, $X_{\pi/2}$ gate phase error, CZ gate phases, etc.), with only a small change in the hyperparameter selection for each specific experiment.

For the native $X_{\pi/2}$ gate, we treat the over/under-rotation as the state of a scalar linear system driven by slow parameter drift.
The state $x_k \equiv \delta\vartheta_k$ is the deviation of the achieved rotation angle from $\pi/2$ at update $k$, and the control $u_k$ is an increment to the amplitude of the $X_{\pi/2}$ drive pulse.
Over the range of angles relevant here the amplitude-to-angle response is linear, so the problem is well described by
\begin{align}
    x_{k+1} &= Ax_k + Bu_k + w_k, \label{eq:lqg_plant} \\
    y_k     &= x_k + v_k, \label{eq:lqg_obs}
\end{align}
with $B = \partial \vartheta / \partial a_{\mathrm{drive}}$ the linear response of the rotation angle to changes in amplitude (measured before the experiment began), $A = 1$, which asserts that the phases have no deterministic evolution between updates, $w_k \sim \mathcal{N}(0, Q)$ the Gaussian process noise that aggregates drift in the state, and $v_k \sim \mathcal{N}(0, R)$ the Gaussian random estimator noise.
The observation $y_k$ is supplied by robust phase estimation (RPE), which returns a point estimate of $\delta\vartheta_k$ whose uncertainty falls close to inverse-linearly in the maximum circuit depth of the RPE generation set (Heisenberg scaling), so that $R$ is primarily set by the deepest generation (Eq.~\ref{eq:R_cov}), rather than by the total number of shots (standard quantum limit).

Given Eqs.~\eqref{eq:lqg_plant}--\eqref{eq:lqg_obs}, the natural regulator is LQG: a Kalman filter supplies the minimum mean-square estimate $\hat{x}_{k|k}$ of the angle error, and a linear-quadratic regulator maps that estimate onto a control action,
\begin{equation}
    u_k = -G\,\hat{x}_{k|k},
    \qquad
    J = \sum_k \left(N\,x_k^2 + M\,u_k^2 \right),
    \label{eq:lqg_cost}
\end{equation}
where $G$ follows from the discrete algebraic Riccati equation.
Two features of this construction matter in practice.
First, the filter weights each new RPE estimate by the ratio of the accumulated state uncertainty to $R$, so the loop does not chase shot noise in a single estimate, which is the dominant failure mode of a naive $u_k \propto -y_k$ correction when the residual angle error approaches the RPE noise floor.
Second, the penalty $M$ bounds the control effort and therefore the excursion in drive amplitude per update, which keeps the loop inside the linear region of the amplitude-to-angle response even when an outlying estimate arrives.
We emphasize that the LQG cost in Eq.~\eqref{eq:lqg_cost} is quadratic in the residual, even though we plot the cost as $|\delta\vartheta_k|$ in Fig.~\ref{fig:opt_convergence} for legibility on a logarithmic axis.

The scheme was deployed episodically rather than continuously.
Every $30$~min the controller wakes and executes $n_{\mathrm{ep}} = 5$ finite-horizon LQG updates, each consisting of an RPE experiment, a Kalman update, and a control action; at the end of the episode the amplitude that produced the lowest measured cost within the episode is retained as the calibrated $X_{\pi/2}$ amplitude until the next episode.
The filter state and its covariance are carried across episodes for the entire week, so that on the slow timescale the loop behaves as an infinite-horizon regulator, with the finite-horizon bursts acting as its measurement and actuation events.
This hybrid arrangement was chosen because our calibration stack already exposed a generic optimizer interface over which the finite-horizon episode could be expressed with no additional infrastructure, and it is best understood as a pseudo-optimization strategy layered on LQG rather than as LQG proper.
Moreover, we did not want a temporal mismatch between recalibration and LQG control updates, so we used the same 30-minute interval for both.

This arrangement carries three costs, none intrinsic to LQG, that a well-tuned single-step loop at a shorter interval would avoid.
First, the greedy selection of the lowest-cost amplitude within an episode breaks the certainty equivalence that makes LQG optimal, and it selects on the measurement noise as well as on the state: an amplitude is retained partly because its particular realization of $v_k$ happened to be favorable, which biases the retained amplitude away from the filter's own estimate by an amount that grows as the residual approaches the RPE noise floor.
Second, running $n_{\mathrm{ep}} = 5$ updates per episode spends five times the RPE experiment time per correction, which is the scarce resource, and it splits those updates into a burst of a few minutes followed by a $30$~min gap.
Drift accumulates with elapsed time, so the state moves much further across the gap than between two updates within a burst, and a single fixed $Q$ cannot describe both spacings; held fixed, the filter carries too small a covariance into each new episode and assigns too little weight to the first measurement it receives, which is the measurement most likely to reveal that the device has moved.
Rescaling $Q$ by the elapsed interval at each prediction step removes this, and is the only one of the three costs correctable without changing the deployment.
Third, a $30$~min interval is blind to any drift faster than roughly an hour.
Such drift is not absent from the data but aliased into the slow samples, where it is indistinguishable from genuine slow drift and inflates the fitted $Q$.
The regulator cannot reject it, since the disturbance has already moved on by the time a correction is applied, so it appears directly in the residual floor.

With optimal hyperparameter optimization over $(A, B, Q, R, N, M)$, or equivalently over the steady-state gains $(G_\infty, K_\infty)$ directly, none of this is necessary.
The loop then reduces to a single open-loop measurement and a single control step per interval, with the interval set by the drift correlation time rather than by convenience.
Since this cuts the experiment cost per correction by a factor of $n_{\mathrm{ep}} = 5$, the correction interval can be shortened from $30$~min to $6$~min at identical calibration duty cycle.

The controller reported here was selected by hand and deployed in the hybrid episodic form described above.
Future work will replace both choices with a systematic search.
The scalar problem depends on the hyperparameters $(Q, R)$ and $(N, M)$ only through the ratios $Q/R$ (for the Kalman filter) and $N/M$ (for the LQR), and is better parameterized directly by the steady-state gains $(G_\infty, K_\infty)$, which are dimensionless and bounded; the correction interval $\Delta t$ enters as a third search dimension, and the allocation of the per-interval experiment budget between RPE maximum depth and shots per generation as a fourth.

The obstacle to such a search is that a single configuration can take time to explore.
We intend instead to \emph{a priori} characterize the drift once, in open loop at uniform cadence with the controller disabled, and to use the resulting drifting trace as a general guide for how to properly select the hyperparameters for infinite-loop regulation based on the measured drift and dispersion about the mean.

\section{Dual control}\label{subsec:dual_estimation}

In our derivation of the LQR controller, we assume knowledge of the control model $B$. However there are elements of $B$ that are not known \textit{a priori} and must be estimated by exploring the effects of control actions on error parameters. In the main section, we described how to estimate $B$ by linear regression on an initial exploration dataset. However, an initial linear regression estimate cannot account for the fact that \textit{the control model itself may drift} over time. As an alternative, we can estimate the control model in a Bayesian fashion by observing the effects of the LQR control law. In this way, we begin with a prior estimate of $B$, update $B$ based on the observed effects, and recalculate a new control law with the updated $B$. This sort of protocol is typically referred to as ``certainty equivalence'' control, and the problem of estimation of $B$ itself is typically called the ``dual control'' problem because it is the dual to the ``primal'' problem of setting the error state $x$ to 0. Including a dual control estimator in our calibration loop provides our algorithm with the ability to self-regulate.

Thus, we may employ a dual Kalman filter \cite{wan1996dual, azam2015dual} for the dual control problem. The operation of the Kalman filter in this context can be thought of as streaming linear regression. 

\subsubsection{Dual Kalman filter}

To derive the dual Kalman filter, we define our dual observations to be innovations $\eta_k = x_{k+1} - x_k$, which are related to the dual state $\vec{B}$ by the relation 
\begin{equation}
    \eta_k = \mathcal{U}_k \vec{B} + v_k
\end{equation}
where $v_k$ is a random variable that represents the uncertainty of an RPE estimate of the innovation $\eta_k$. Then, the Kalman update equations that provide an optimal estimator $\hat{B}_k$ of $\vec{B}$ and its uncertainty $\Sigma_k$ are
\begin{equation}
    \hat{B}_{k+1} = \hat{B}_k + K^B_{k+1} (\eta_{k+1} - \mathcal{U}_{k+1} \hat{B}_k)
\end{equation}
\begin{equation}
    \Sigma_{k+1} = (\mathbbm{1} - K^B_{k+1} \mathcal{U}_{k+1}) \Sigma_{k}
\end{equation}
where $K^B_{k+1}$ is the dual Kalman gain 
\begin{equation}
    K^B_{k+1} = \Sigma_{k}  \mathcal{U}_{k+1}^T ( \mathcal{U}_{k+1}  \Sigma_{k}  \mathcal{U}_{k+1} ^T + R^B_{k+1})^{-1}
\end{equation}
and $R^B_{k+1}$ is the covariance of RPE observations, which may be set to twice the square of the standard RPE uncertainty in Eq.~\ref{eq:R_cov}. 

To initialize a dual Kalman filter to estimate $B$, we require an initial prior $\hat{B}_0$ and uncertainty $\Sigma_0$. This may be defined in at least two ways: 1) using physical intuition about the effects of controls or 2) starting with a small linear regression experiment. The prior estimate may have substantial error, and the dual estimate will correct this error in real time.

Our dual estimation approach may also be straightforwardly amended to allow for the possibility of drift in the control model itself. This is done, per the usual Kalman recipe, by adding a matrix $Q^B$ to the dual Kalman covariance $\Sigma_k$ before each update. In practice, one should be careful about how this is done. We do not expect $B$ to drift on the time-scale of a calibration iterate, but we might expect $B$ to change over long time periods between calibration iterates. To model this effect, we add uncertainty to $\Sigma_k$ that grows like the time between calibration (and dual estimation) cycles. 

\bibliography{refs.bib}

\end{document}